\documentclass[12pt, a4paper]{article}
\usepackage{amsmath}
\usepackage[english]{babel}
\usepackage{amsfonts}
\usepackage{booktabs}
\usepackage{hhline}
\usepackage{enumerate}
\usepackage{placeins}
\usepackage{xcolor}
\usepackage[pagewise,running]{lineno}
\usepackage{longtable}
\usepackage{float}
\usepackage{rotating}
\usepackage{lscape}
\usepackage{tabularx}
\usepackage{comment}
\usepackage{graphicx}
\usepackage{breqn}
\usepackage[utf8]{inputenc}
\usepackage{amsthm,amssymb}
\usepackage{mathrsfs}
\usepackage{rotating}
\usepackage{color}
\usepackage[top=1in, bottom=1in, left=1in, right=1in]{geometry}
\numberwithin{figure}{section}
\usepackage[ruled]{algorithm}
\usepackage{algorithmic}
\usepackage{soul}

\newtheorem{theorem}{Theorem}[section]
\newtheorem{lemma}[theorem]{Lemma}

\newtheorem{proposition}[theorem]{Proposition}
\newtheorem{example}[theorem]{Example}
\newtheorem{remark}[theorem]{Remark}
\newtheorem{definition}[theorem]{Definition}

\newcommand{\Z}{\mathbb{Z}}

\newcommand{\zero}{{\mathbf{0}}}

\newcommand{\C}{{\cal C}}
\newcommand{\D}{{\cal D}}
\newcommand{\R}{{\cal R}}
\newcommand{\G}{{\cal G}}
\newcommand{\A}{{\cal A}}

\newcommand{\zps}{\mathbb{Z}_{p^s}}
\newcommand{\zpzps}{\mathbb{Z}_{p}\mathbb{Z}_{p^2}\ldots\Z_{p^s}}

\newcommand{\zpa}{\Z_p^{\alpha_1}\times \Z_{p^2}^{\alpha_2}\times\cdots\times\Z_{p^s}^{\alpha_s}}
\newcommand{\type}{(\alpha_1,\dots,\alpha_s;t_1,\dots,t_s)}

\newcommand{\vc}{{\mathbf{c}}}
\newcommand{\vw}{{\mathbf{w}}}

\newcommand{\vu}{{\mathbf{u}}}

\newcommand{\vg}{{\mathbf{g}}}
\newcommand{\T}{{\operatorname{Tor}}}

\date{}
\begin{document}
\title{On $\zpzps$-additive cyclic codes.\thanks{This work has been partially supported by the Spanish Government under grant PID2025-170476NB-I00, and by the Catalan AGAUR under grant 2025 SGR 01375.}
}
\author{Cristina Fern\'andez-C\'ordoba\thanks{Universitat Autònoma de Barcelona, Cerdanyola del Vallès, Spain. Email: cristina.fernandez@uab.cat.} \and Om Prakash Pandey\thanks{Banaras Hindu University, Varanasi, India. Email: opandey1302@bhu.ac.in.} \and Merc\`e Villanueva\thanks{Universitat Autònoma de Barcelona, Cerdanyola del Vallès, Spain. Email: merce.villanueva@uab.cat.}}
\maketitle

\begin{abstract}
Additive cyclic codes over mixed alphabets provide a natural algebraic framework for combining codes over different finite chain rings. In this paper, we study the structure and generator polynomials of $\zpzps$-additive cyclic codes, generalizing previous results for codes over two and three mixed alphabets, such as $\Z_2\Z_4$-additive, $\Z_2\Z_4\Z_8$-additive, $\Z_{p^r}\Z_{p^s}$-additive, and finally $\Z_{p^r}\Z_{p^s}\Z_{p^t}$-additive cyclic codes. We first present an algorithm to compute the generator polynomials of a cyclic $\Z_{p^s}$-additive code. We then identify $\zpzps$-additive cyclic codes as $\mathbb{Z}_{p^s}[x]$-submodules of the ambient module $\mathcal{R}_{\boldsymbol{\alpha}} = \prod_{i=1}^{s} \mathbb{Z}_{p^i}[x]/\langle x^{\alpha_i}-1\rangle$, and use this description to determine the form of their generator polynomials $\mathbf{g}_1(x), \dots, \mathbf{g}_s(x)$, the divisibility conditions these polynomials must satisfy and we characterize when such codes are separable. We provide a recursive algorithm for computing the generator polynomials in the mixed case. Finally, we construct a minimal generating set for these codes.
\end{abstract}

\section*{Keywords}
MAGMA package, $\zpzps$-additive cyclic codes, Generator polynomials, Minimal generating set.
\section{Introduction}
Additive codes over mixed alphabets have attracted considerable attention because they provide a natural framework for combining codes over different finite rings. One of the first important examples is the class of $\mathbb{Z}_2\mathbb{Z}_4$-additive codes, introduced in \cite{BFPRV10}. In such codes, the coordinate positions are divided into two parts: one part consists of symbols from $\mathbb{Z}_2$, while the other consists of symbols from $\mathbb{Z}_4$. This idea was subsequently generalized to codes over mixed
alphabets whose components are rings. In particular, we consider when the rings are copies of $\Z_{p^i}$, for different integers $i>1$ and a fixed prime number $p$. First, it was extended to $\mathbb{Z}_2\mathbb{Z}_{2^s}$-additive codes in \cite{AS13} and, more generally, to $\mathbb{Z}_{p^r}\mathbb{Z}_{p^s}$-additive codes in \cite{AS14}. These generalizations provide a unified setting for studying additive codes over two different powers of the same prime. In particular, \cite{AS13} and \cite{AS14} investigate their algebraic structure, obtain standard forms for generator and parity-check matrices, and establish bounds for their minimum distance.  
Later, these codes were generalized to $\Z_2\Z_4\Z_8$-additive codes \cite{Z248-cyclic,Z248-Hadamard,Z248-counting}, and to $\mathbb{Z}_{p^r}\mathbb{Z}_{p^s}\mathbb{Z}_{p^t}$-additive codes in \cite{MK24}.
More recently, as a generalization of all the above additive codes over two and three mixed alphabets, the researchers studied $\zpzps$-additive codes in \cite{DFSU26} and discussed the linearity of such codes under the Gray image of these codes over their underlying field. Subsequently, in \cite{ISIT2026}, a generator matrix in standard form, the extended type, and a parity-check matrix for these codes were presented. Motivated by these previous works, we aim to study the cyclicity of $\zpzps$-additive codes and their generator polynomials with their associated conditions. Then we present an algorithm method to compute the generator polynomials of this class of codes.

\par
Cyclic codes form one of the most fundamental and extensively studied families in coding theory. Their importance comes largely from the fact that the cyclic-shift property allows the code to be studied using polynomial algebra. The structure and generators of cyclic codes over the rings $\mathbb{Z}_{p^m}$ have already been discussed in \cite{CS95} and \cite{KL97}. More recently, this cyclic viewpoint has been extended to double cyclic codes. In a double cyclic code, the coordinate positions are separated into two parts, and cyclic shifts are applied independently to the two parts while preserving the code. Clearly, when one of the two parts is empty, the usual notion of a cyclic code is recovered. Examples of double cyclic codes over $\mathbb{Z}_2$ and $\mathbb{Z}_4$ can be found in \cite{BFT18} and \cite{GSWF16}, respectively.\par
The combination of mixed-alphabet additive codes with cyclicity leads naturally to $\mathbb{Z}_2\mathbb{Z}_4$-additive cyclic codes, introduced in \cite{ASA14} and \cite{BFT16}. These codes are closed under a simultaneous cyclic shift of the $\mathbb{Z}_2$-coordinates and the $\mathbb{Z}_4$-coordinates. This additional structure makes it possible to describe the codes in terms of polynomial modules, providing useful algebraic tools for determining their generators and other properties. As a generalization of the results for $\mathbb{Z}_2\mathbb{Z}_4$-additive cyclic codes, the generator polynomials of $\mathbb{Z}_{p^r}\mathbb{Z}_{p^s}$-additive cyclic codes with a minimal spanning set in terms of these generator polynomials have been investigated in \cite{BFT18-2}. Furthermore, for a given $\mathbb{Z}_2\mathbb{Z}_4$-additive cyclic code, an algorithm to compute the generator polynomials satisfying all the conditions of it is also discussed in \cite{BFT16-2}.\par

More generally, the study of additive cyclic codes over three different powers of a prime, i.e., $\Z_2\Z_4\Z_8$-additive cyclic codes, $\mathbb{Z}_{p^r}\mathbb{Z}_{p^r}\mathbb{Z}_{p^s}$-additive cyclic codes and $\mathbb{Z}_{p^r}\mathbb{Z}_{p^s}\mathbb{Z}_{p^t}$-additive cyclic codes have also been considered by respective researchers as in   \cite{Z248-cyclic}, \cite{FPU22} and \cite{MK24}, respectively. They investigated the generator polynomials and minimal generating sets of this family of codes, along with the structure of their dual codes. Motivated by these previous works, we aim to study the cyclicity of $\zpzps$-additive codes and their generator polynomials with their associated conditions. Then we present an algorithm method to compute the generator polynomials of this class of codes.

\section{$\Z_{p^s}$-additive and $\zpzps$-additive codes}
Let $p$ be a prime and let $s\geq 1$ be an integer. We denote by $\Z_{p^s}$ the ring of integers modulo modulo $p^s$, and by $\Z_{p^s}^n$ the set of all $n$-tuples over $\Z_{p^s}$. A code over $\Z_p$ of length $n$ is a nonempty subset of $\Z_p^n$, and it is called linear if it is a vector subspace of $\Z_p^n$. More generally, a nonempty subset $\C\subseteq \Z_{p^s}^n$ is called a $\Z_{p^s}$-additive code if it is a subgroup of $\Z_{p^s}^n$. The class of $\Z_{p^s}$-additive codes, initially introduced as $p$-adic codes in \cite{CS95}, has been extensively investigated; see, for example, \cite{DL04}. Since $\C$ is a subgroup of  the finite abelian group $\Z_{p^s}^n$, the fundamental theorem of finite abelian groups implies that $\C\cong\Z_{p}^{t_1}\times\Z_{p^{2}}^{t_2}\times\cdots\times\Z_{p^s}^{t_s}$, for some nonnegativeintegers $t_1,t_2,\ldots,t_s$. Accordingly, we say that $\C$ is a $\Z_{p^s}$-additive code of type $(n;t_1,\ldots,t_s)$ and hence $|\C|=p^{t_1+2t_2+\cdots+st_s}$. For an element $u\in\Z_{p^s}$, its order, denoted by $o(u)$, is the smallest positive integer $m$ such that $mu=0$.

\begin{lemma} \label{lem:BaseZps}\cite{CS95}
Let $\C$ be a $\Z_{p^s}$-additive code of type $(n;t_1,\dots,t_s)$. Then there exists a collection of codewords
$$
S=\{\vu^1_{j_1}\}_{1\leq j_1\leq t_1}
\cup\cdots\cup \{\vu^s_{j_s}\}_{1\leq j_s\leq t_s},
$$
where $o(\vu^\ell_{j_\ell})=p^\ell$ for every $\ell\in\{1,\dots,s\}$, such that $S$ forms a basis of $\C$.
\end{lemma}

Let $\C$ be a $\Z_{p^s}$-additive code of type $(n;t_1,t_2,\dots,t_s)$. A
matrix $\G$ whose rows form a basis of $\C$ is called a generator
matrix of $\C$. By the lemma above, the number of rows of $\G$ is
$t=t_1+t_2+\cdots+t_s.$ 

In \cite{CS95}, a standard form for generator matrices of $\Z_{p^s}$-additive codes is established. More precisely, it is shown that every $\Z_{p^s}$-additive code $\C$ is permutation equivalent to a code $\C'$ admitting a generator matrix $\G'$ in standard form. This matrix can be written in the form
\begin{equation}\label{Gmatrix}
\G'=\left(\begin{array}{ccccccc}
p^{s-1}A_{1,1}  & p^{s-1}I_{t_1} & \zero  & \cdots & \zero & \zero & \zero\\
p^{s-2}A_{2,1}  & p^{s-2}A_{2,2} & p^{s-2}I_{t_2} & \cdots & \zero & \zero & \zero\\
\vdots & \vdots & \vdots & \ddots & \vdots & \vdots&  \vdots\\
 p^2A_{s-2,1} & p^2A_{s-2,2}& p^2A_{s-2,3}&\cdots  & p^2I_{t_{s-2}} &  \zero & \zero\\
 pA_{s-1,1} &   pA_{s-1,2} &  pA_{s-1,3} & \cdots & pA_{s-1,s-1} & pI_{t_{s-1}} & \zero\\
 A_{s,1} & A_{s,2}  &  A_{s,3} &\cdots & A_{s,s-1}& A_{s,s} &I_{t_s} \\
\end{array}\right),
\end{equation}
where $A_{i,j}$ are matrices with entries in $\{0,1,\dots,p^{s-j+1}-1\}\subseteq\Z_{p^s}$ for all $j\in \{1,\dots,s\}$ and $i\in \{j,\dots,s\}$, and $I_k$ is the identity matrix of size $k\times k$.

For each $i\in\{1,\dots,s\}$, we consider the natural surjective ring homomorphism
\[
\begin{array}{rcl}
\rho_i:\mathbb{Z}_{p^s}&\longrightarrow&\mathbb{Z}_{p^i}\\
a &\mapsto& a\pmod{p^i}.
\end{array}
\]
Note that $\rho_s$ is the identity map. For $a\in\zps$ and $b\in\mathbb{Z}_{p^i}$, where $i\leq s$, we define the external multiplication $a*b=\rho_i(a)b$. Thus, for all $i\in \{1,\dots,s\}$, $\mathbb{Z}_{p^i}$ becomes a $\zps$-module with respect to this multiplication.

Consider codes in the ambient space $\zpa$, where $\alpha_1,\ldots,\alpha_s$ are nonnegative integers. An element $\vu\in\zpa$ is written in block form as $\vu=(\vu_1\mid\vu_2\mid\cdots\mid\vu_s),$ where $\vu_i=(u_{i,1},\ldots,u_{i,\alpha_i})\in\Z_{p^i}^{\alpha_i}$ for each $i\in\{1,\ldots,s\}$. Then for any $a\in\zps$ and $\vu\in\zpa$, define a multiplication $*$ as follows: \[a*\vu=\big(\rho_1(a)\vu_1\mid \rho_2(a)\vu_2\mid\cdots\mid \rho_s(a)\vu_s\big). \] With this external multiplication, $\zpa$ forms a $\zps$-module.
\begin{definition}\em
A $\zpzps$-additive code $\C$ is a $\zps$-submodule of $\zpa$.
\end{definition} 
%{\color{blue}These codes were studied in \cite{DFSU26,ISIT2026}???.}
The order of $\vu$, denoted by $o(\vu)$, is the smallest positive integer $m$ such that $m\vu=(\zero\mid\zero\mid\cdots\mid\zero).$
Since the order of a vector is determined by the orders of its components, we have
$o(\vu)=\max\{o(\vu_i)\mid i\in{1,\ldots,s}\}.$

% Let $\C$ be a $\zpzps$-additive code. As an additive subgroup of $\zpa$, the code $\C$ is isomorphic, as an abelian group, to $
% \Z_p^{t_1}\times\Z_{p^2}^{t_2}\times\cdots\times\Z_{p^s}^{t_s}
% $ for some nonnegative integers $t_1,\ldots,t_s$. As for codes over $\Z_p^s$, we say that $\C$ has type $(\alpha_1,\ldots,\alpha_s;t_1,\ldots,t_s).$ In particular, $
% |\C|=p^{t_1+2t_2+\cdots+st_s}.$

For each $i\in\{1,\ldots,s\}$, let $X_i$ be the set of
$\Z_{p^i}$-coordinate positions, so that $|X_i|=\alpha_i$.
We assume that the coordinate sets are ordered consecutively, namely,
$X_1=\{1,\ldots,\alpha_1\}$ and, for $i\in\{2,\ldots,s\}$,
$X_i=\{\alpha_1+\cdots+\alpha_{i-1}+1,\ldots,\alpha_1+\cdots+\alpha_i\}.$
The punctured code of $\C$ with respect to $X_i$, denoted by $\C_{X_i}$, is obtained by deleting all coordinates whose positions do not belong to $X_i$. Hence, $\C_{X_i}$ is a $\Z_{p^i}$-additive code of length $\alpha_i$. In particular, if $\vu=(\vu_1\mid\vu_2\mid\cdots\mid\vu_s)\in\C,$ then
$\vu_i\in\C_{X_i}$ for every $i\in\{1,\ldots,s\}$.
As a subgroup of the finite abelian group
$\mathbb{Z}_{p}^{\alpha_1}\times\mathbb{Z}_{p^2}^{\alpha_2}\times\cdots\times\mathbb{Z}_{p^s}^{\alpha_s}$,
every $\zpzps$-additive code $\C$ is, by the fundamental theorem of finite
abelian groups, isomorphic to a group of the form
$\mathbb{Z}_p^{t_1} \times \mathbb{Z}_{p^2}^{t_2} \times\cdots\times
\mathbb{Z}_{p^s}^{t_s}$. Following \cite{DFSU26}, such a code is said to
be of type $\type$, and the size of the code $\C$ is
$|\C| = p^{t_1+2t_2+\cdots+st_s}$. The code $\C$ is said to be separable if $\C=\C_{X_1}\times \C_{X_2}\times\cdots\times \C_{X_s}$.

In \cite{ISIT2026}, an extended type for a $\zpzps$-additive code and a
standard form for generator matrices of $\zpzps$-additive codes
were established.

\begin{theorem}[\cite{ISIT2026}]\label{theorem:genMat}
Let $\C$ be a $\zpzps$-additive code. Then $\C$ is permutation equivalent to a $\zpzps$-additive code $\C'$  with a generator matrix of the form 
\begin{equation}
    \label{eq: GMSF}
    \G' = (\G_{i,j})_{1\leq i,j\leq s},
\end{equation}
where
\begin{equation}\label{eq:bloc}
     \G_{i,j} = \left(\begin{array}{cccccc} 
         p^{j-i+1}A^j_{i,0}&\cdots& p^{j-i+1}A^j_{i,i-2}& \zero & \zero & \zero\\
         p^{j-i}B^j_{i,0}&\cdots& p^{j-i}B^j_{i,i-2}& p^{j-i}B^j_{i,i-1}& p^{j-i}I_{\kappa_{i,j}} & \zero\\
         p^{j-i}C^j_{i,0}&\cdots& p^{j-i}C^j_{i,i-2}& p^{j-i}C^j_{i,i-1}& \zero & \zero\\
    \end{array}\right)
\end{equation} if $i\leq j$, and otherwise
\begin{equation}
\G_{i,j} = \left(\begin{array}{cccc} 
D^j_{i,0} & \dots & D^j_{i,j-1} & \zero \\
\end{array}\right);
\end{equation}

\begin{itemize}
\item $A^j_{i,\ell}$, $B^j_{i,\ell}$, $C^j_{i,\ell}$, and $D^j_{i,\ell}$ are matrices with entries in $\{0,\dots,p^{j-i}-1\}\subseteq\Z_{p^j}$ for all $i,j\geq 1$ and $\ell\geq 0$;
\item $A^j_{i,0}$ and $D^j_{i,0}$ are of size $ (\sum_{\rho=j+1}^s \kappa_{i,\rho}) \times (\alpha_j-\sum_{\delta=1}^j\kappa_{\delta,j}) $, and $A^j_{i,\ell}$ and $D^j_{i,\ell}$ are of size $ (\sum_{\rho=j+1}^s \kappa_{i,\rho}) \times\kappa_{\ell,j}$ if $\ell\geq 1$;
\item $B^j_{i,0}$ is of size $\kappa_{i,j} \times (\alpha_j-\sum_{\delta=1}^j\kappa_{\delta,j})$, and $B^j_{i,\ell}$ is of size $ \kappa_{i,j} \times \kappa_{\ell,j}$, if $\ell\geq 1$; and
\item $C^j_{i,0}$ is of size $ (\sum_{\rho=i}^{j-1} \kappa_{i,\rho}) \times (\alpha_j-\sum_{\delta=1}^j\kappa_{\delta,j})$, and $C^j_{i,\ell}$ is of size $ (\sum_{\rho=i}^{j-1} \kappa_{i,\rho}) \times \kappa_{\ell,j}$ if $\ell\geq 1$.
\end{itemize}
\end{theorem}

We can also write the generator matrix of $\C$ as \[G=(G_{X_1}\mid G_{X_2}\mid\cdots\mid G_{X_s}),\] where $G_{X_i}$ is a matrix of size $t\times\alpha_i$ and $t=t_1+t_2+\cdots+t_s$.

If $\C$ is a $\zpzps$-additive code with a generator matrix permutation equivalent to the matrix given in Theorem~\ref{theorem:genMat}, then we say that $\C$ is of extended type $(\alpha_1,\dots,\alpha_s;K)$, where $K=(\kappa_{i,j})_{1\leq i,j \leq s}$ with $\kappa_{i,j}=0$ if $i>j$. It is also proven in \cite{ISIT2026} that for any $i\in\{1,\dots,s\}$, 
    \begin{equation}\label{eq:ti_sum_kappa}
        t_i= \sum_{j=1}^s \kappa_{i,j}.
    \end{equation}

\section{Generator polynomial for $\Z_{p^s}$-additive cyclic codes}

\par
For a vector $\mathbf{c}=(c_0,c_1, \dots, c_{n-1})\in\Z_{p^s}^n$, define the cyclic shift of $\mathbf{c}$ by $\tau_n(\mathbf{c})=(c_{n-1}, c_0,$ $c_1,\dots,c_{n-2})$. A $\Z_{p^s}$-additive code $\C$ of length $n$ is called $\Z_{p^s}$-additive cyclic code if for all $\vc\in \C$, we have $\tau_n(\vc)\in \C$. Under the usual correspondence of vectors and polynomials, that is, $(c_0,c_1,\ldots,c_{n-1})\longleftrightarrow c_0+c_1x+\cdots+c_{n-1}x^{n-1}$, the ambient space $\Z_{p^s}^n$ can be identified with the quotient ring $\mathbb{Z}_{p^s}[x]/\langle x^n-1\rangle$. Thus, a $\mathbb{Z}_{p^s}$-additive cyclic code of length $n$ can be viewed as an ideal of $\mathbb{Z}_{p^s}[x]/\langle x^n-1\rangle$.\par
For polynomials $g_1(x),\dots, g_r(x)$ in a ${\mathbb{Z}}_{p^s}[x]$-module, we denote by $\langle g_1(x),\dots, g_r(x) \rangle$ the ${\mathbb{Z}}_{p^s}[x]$-submodule generated by $g_1(x),\dots, g_r(x)$. Let $\mathcal{C}$ be a $\mathbb{Z}_{p^s}$-additive cyclic code of length $n$. We assume throughout that $\gcd(n,p)=1$. In this case, the polynomial $x^n-1$ has a unique decomposition as a product of basic irreducible polynomials that are pairwise coprime over ${\mathbb{Z}}_{p^s}[x]$.

\begin{lemma}\cite[Theorem 3.5]{DL04} \label{lemma:3.1} 
Let $\C$ be a $\mathbb{Z}_{p^s}$-additive cyclic code of length $n$. Then, there exist polynomials $f_0(x),f_1(x),\dots,f_{s-1}(x)$ in $\mathbb{Z}_{p^s}[x]$ such that $\C$ is generated by $\{f_0(x),pf_1(x),\dots,p^{s-1}f_{s-1}(x)\}$ and $f_{s-1}(x)\mid f_{s-2}(x)\mid \dots\mid f_0(x)\mid x^{n}-1$.
\end{lemma}
\begin{lemma}\cite{CS95} \label{lemma:3.2} 
Let $\C$ be a $\mathbb{Z}_{p^s}$-additive cyclic code of length $n$  and $f_0(x),f_1(x),\dots,f_{s-1}(x)$ be polynomials in $\mathbb{Z}_{p^s}[x]$ such that $\C$ is generated by $\{f_0(x),pf_1(x),\dots,p^{s-1}f_{s-1}(x)\}$ and $f_{s-1}(x)\mid f_{s-2}(x)\mid \dots\mid f_0(x)\mid x^{n}-1$. Then 
$$
\C=\langle f_0(x)+pf_1(x)+\dots+p^{s-1}f_{s-1}(x)\rangle.$$
\end{lemma}

For $a\in\Z_{p^s}$, we denote by $\overline{a}$ its reduction modulo $p$, viewed as an element of $\Z_p$. Similarly, for $\vc\in\Z_{p^s}^n$, we denote by $\overline{\vc}$ its componentwise reduction modulo $p$. For $f(x)\in\Z_{p^s}[x]$, we denote by $\overline{f}(x)$ the polynomial obtained by reducing each coefficient of $f(x)$ modulo $p$.

\begin{definition}\em\cite[Definition 6.1]{DP07}\label{def-torsion}
Let $\C$ be a $\mathbb{Z}_{p^s}$-additive code of length $n$. For $0\leq i\leq s-1$, the $i$-th torsion code of $\C$ is defined by
$$\T_i(\C) = \{\overline{\mathbf{c}}\in\mathbb{Z}_p^n: p^i \mathbf{c}\in \C\}.$$
The code $\T_0(\C)$ is also called the residue code of $\C$, and it is denoted by $\operatorname{Res}(\C)=\T_0(\C)$. Note that $\T_i(\C)$ is a linear code over $\Z_p$. Moreover, we have the chain
\begin{equation}\label{eq:ChainTor}
\T_0(\C) \subseteq \T_1(\C) \subseteq \cdots \subseteq \T_{s-1}(\C).
\end{equation}
\end{definition}
\begin{remark}\em
If $\C$ is a $\mathbb{Z}_{p^s}$-additive code of type $(n;t_1,t_2,\ldots,t_s),$ then $\T_i(\C)$ is a linear code over $\mathbb{Z}_p$ of dimension $t_{s-i}+t_{s-i+1}+\cdots+t_s,$ for $0\leq i\leq s-1.$
\end{remark}
\begin{lemma}
Let $\C$ be a $\mathbb{Z}_{p^s}$-additive cyclic code of length $n$.
Then $\T_i(\C)$ is a cyclic code over $\mathbb{Z}_p$
for every $0\leq i\leq s-1$.
\end{lemma}
\begin{proof}
Let $\overline{\mathbf{c}}\in\T_i(\C)$. By Definition~\ref{def-torsion}, there exists $\mathbf{c}\in\mathbb{Z}_{p^s}^n$ such that $p^i \mathbf{c}\in \C.$ Since $\C$ is cyclic, $\tau_n(p^i \mathbf{c})=p^i\tau_n(\mathbf{c})\in \C$. It follows again from Definition~\ref{def-torsion} that the reduction of $\tau_n(\mathbf{c})$ modulo $p$, i.e., $\overline{\tau_n(\mathbf{c})}=\tau_n(\overline{\mathbf{c}})$, is in $\T_i(\C)$. Hence, $\T_i(\C)$ is a cyclic code over $\mathbb{Z}_p$.
\end{proof}

\begin{theorem}\label{theo:generatorsZps}
Let $\C$ be a $\mathbb{Z}_{p^s}$-additive cyclic code of length $n$. Suppose that, for $0\leq i\leq s-1$, $\T_i(\C)=\langle \bar{f}_i(x)\rangle$, where $\bar{f}_i(x)\in\mathbb{Z}_p[x]$ and $\bar{f}_i(x)\mid x^n-1$.  Let $f_i(x)$ be the Hensel lift of $\bar{f}_i(x)$ to $\Z_{p^s}[x]$. Then we have that $f_{s-1}(x)\mid f_{s-2}(x)\mid \dots\mid f_0(x)\mid x^{n}-1$ and $$\C=\langle f_0(x)+pf_1(x)+\dots+p^{s-1}f_{s-1}(x)\rangle.$$
\end{theorem}
\begin{proof}
Let $\D= \left\langle f_0(x),\, pf_1(x),\, p^2f_2(x),\, \ldots,\, p^{s-1}f_{s-1}(x) \right\rangle.$ We first show that $\D\subseteq\C$. Since $\T_i(\mathcal C)=\langle\bar f_i(x)\rangle$ for $0\leq i\leq s-1$ and $f_i(x)$ denotes the Hensel lift of $\bar f_i(x)$, then by Definition~\ref{def-torsion}, we have $f_0(x),pf_1(x),p^2f_2(x),\ldots,p^{s-1}f_{s-1}(x)\in\C$. Consequently, $ \D\subseteq\C$.\par

 Conversely, let $c(x)\in\C$. Since $\T_0(\C)=\operatorname{Res}(\C)=\langle\bar f_0(x)\rangle$, we have $\overline{c}(x)\in\langle\bar f_0(x)\rangle$. Hence, there exists $\bar a_0(x)\in\mathbb{Z}_p[x]$ such that $\overline{c}(x)=\bar a_0(x)\bar f_0(x)$. Let $a_0(x)\in\mathbb Z_{p^s}[x]$ be the Hensel lift of $\bar a_0(x)$. Then $c(x)-a_0(x)f_0(x)\equiv0\pmod p$. Thus, for some $c_1(x)\in\mathbb Z_{p^s}[x]$, $c(x)=a_0(x)f_0(x)+pc_1(x)$.\par 

Since $c(x)\in\C$ and $f_0(x)\in\C$, it follows that $pc_1(x)\in\C$. So by  Definition~\ref{def-torsion}, we obtain $\bar c_1(x)\in\T_1(\C)=\langle\bar f_1(x)\rangle$. Therefore, there exists $\bar a_1(x)\in\mathbb{Z}_p[x]$ such that $\bar c_1(x)=\bar a_1(x)\bar f_1(x)$. Taking the Hensel lift $a_1(x)\in\mathbb Z_{p^s}[x]$ of $\bar a_1(x)$, we obtain $c_1(x)-a_1(x)f_1(x)\equiv0\pmod p$. Hence, for some $c_2(x)\in\mathbb{Z}_{p^s}[x]$, $c_1(x)=a_1(x)f_1(x)+pc_2(x)$ and therefore, 
$$c(x)=a_0(x)f_0(x)+pa_1(x)f_1(x)+p^2c_2(x).$$
Now, since $pc_1(x)=c(x)-a_0(x)f_0(x)\in\C$ and $c_1(x)-a_1(x)f_1(x)=pc_2(x)$, we have $p^2c_2(x)=pc_1(x)-pa_1(x)f_1(x)\in\mathcal C$. Thus, again by Definition~\ref{def-torsion}, we obtain $\overline{c_2(x)}\in\T_2(\C)=\langle\bar f_2(x)\rangle$.
Continuing this process, we obtain
\[ c(x) = a_0(x)f_0(x)+pa_1(x)f_1(x)+p^2a_2(x)f_2(x)+\cdots+p^{s-1}a_{s-1}(x)f_{s-1}(x)+p^sc_s(x).
\]
Since $p^s=0$ in $\mathbb{Z}_{p^s}$, the last term vanishes. Therefore, $c(x)\in \D$ and hence $\C\subseteq \D$.

Note that, by Equation \ref{eq:ChainTor}, we have 
$$\langle\bar f_0(x)\rangle\subseteq\langle\bar f_1(x)\rangle\subseteq\cdots\subseteq\langle\bar f_{s-1}(x)\rangle.$$
Hence $\bar f_{s-1}(x)\mid\bar f_{s-2}(x)\mid\cdots\mid\bar f_0(x)\mid x^n-1$. This implies that $f_{s-1}(x)\mid f_{s-2}(x)\mid \dots\mid f_0(x)\mid x^{n}-1$. Therefore, by Lemma~\ref{lemma:3.2}, we have that $\C=D$. This completes the proof.
\end{proof}

Let $\C$ be a $\Z_{p^s}$-additive cyclic code. Algorithm~\ref{alg:ZpsCyclicGeneratorPolynomial} describes the construction of the polynomials $f_0(x),$ $f_1(x),\dots,$ $f_{s-1}(x)$, such that $f_{s-1}(x)\mid f_{s-2}(x)\mid \dots\mid f_0(x)\mid x^{n}-1$ and $\C=\langle f_0(x)+pf_1(x)+\dots+p^{s-1}f_{s-1}(x)\rangle$ as stated in Theorem~\ref{theo:generatorsZps}. Examples~\ref{ex:GenPolyZ8} and \ref{ex:GenPolyZ27} illustrate the application of Algorithm~\ref{alg:ZpsCyclicGeneratorPolynomial} to $\Z_{p^s}$-additive cyclic codes of different lengths.

\begin{algorithm}[ht!]
    \caption{Given a $\Z_{p^s}$-additive cyclic code $\C$ of length $n$, compute the polynomials $f_0(x), f_1(x),\dots, f_{s-1}(x)\in \Z_{p^s}[x]$ such that $\C=\langle f_0(x)+pf_1(x)+\dots+p^{s-1}f_{s-1}(x)\rangle$ and $f_{s-1}(x)\mid f_{s-2}(x)\mid \dots\mid f_0(x)\mid x^{n}-1$.}
    \label{alg:ZpsCyclicGeneratorPolynomial}
    \begin{algorithmic}[1]
        \REQUIRE \hspace{-2.5pt}A $\mathbb{Z}_{p^s}$-additive cyclic code $\C$ of length $n$, with $p$ prime, $s\geq 1$, and $\gcd(n,p)=1$

        %\STATE Define $\FF:=\mathbb{Z}_p$ and $\R:=\mathbb{Z}_{p^s}$
        
        %\STATE Compute the residue code
        %$\operatorname{Res}(\C):=\{\mu(\mathbf{c})\in\mathbb{Z}_p^n:\mathbf{c}\in\C\}$,
        %where $\mu(a)=a\bmod p$
        
        %\STATE Determine the generator polynomial $\overline{f}_0(x)$ of $\operatorname{Res}(\C)$ over $\FF$
        
        %\IF{$\overline{f}_0(x)=0$}
        %    \STATE Set $\overline{f}_0(x):=x^n-1$
        %\ENDIF
        \vspace{0.5em}
        \FOR{$i:=0,1,\dots,s-1$}
            \STATE Compute the torsion code
            $\operatorname{Tor}_i(\C):=
            \{\overline{\mathbf{c}}\in\mathbb{Z}_p^n:p^i\mathbf{c}\in\C\}$ over $\Z_p$
            
            \STATE Determine the generator polynomial $\overline{f}_i(x)$ of $\operatorname{Tor}_i(\C)$ over $\Z_p$

            \STATE Compute $f_i(x)$ over $\Z_{p^s}$ as the Hensel lift of $\overline{f}_i(x)$ 
            %\IF{$\overline{f}_i(x)=0$}
            %    \STATE Set $\overline{f}_i(x):=x^n-1$
            %\ENDIF
        \ENDFOR
        
        %\STATE Factor $x^n-1$ over $\FF$ into its distinct monic irreducible factors
        %$\overline{g}_1(x),\ldots,\overline{g}_t(x)$
        
        %\STATE Compute the Hensel lifts $g_1(x),\ldots,g_t(x)$ of
        %$\overline{g}_1(x),\ldots,\overline{g}_t(x)$ to $\R[x]$
        
        %\STATE Define $\operatorname{fsSeq}:=
        %[f_0(x),f_1(x),\ldots,f_{s-1}(x)]$
        
        \STATE Construct the generator polynomial
        $f(x):=f_0(x)+pf_1(x)+\cdots+p^{s-1}f_{s-1}(x)$
        \vspace{0.5em}
        \RETURN The sequence $[f_0(x),f_1(x),\ldots,f_{s-1}(x)]$ and  $f(x)$
    \end{algorithmic}
\end{algorithm}

\begin{example}\em \label{ex:GenPolyZ8}
Let $\C=\left\langle x^4+7x^3+3x^2+4x+3\right\rangle\subseteq\mathbb{Z}_{8}[x]/\langle x^7-1\rangle$ be a $\Z_8$-additive cyclic code of length $7$. We have that 
\begin{align*}
    \T_0(\C)=&\left\langle x^4+x^3+x^2+1 \right\rangle=\langle\bar f_0(x)\rangle,\\
    \T_1(\C)=&\left\langle x^3+x+1 \right\rangle=\langle\bar f_1(x)\rangle,\\
    \T_2(\C)=&\langle 1\rangle=\langle\bar f_2(x)\rangle.
\end{align*}
Using Magma Computation algebra system \cite{BCP97}, we get the polynomials $f_0(x)=x^4+5x^3+7x^2+2x+1$, $ f_1(x)=x^3+6x^2+5x+7$ and $ f_2(x)=1$ over $\mathbb{Z}_{8}$ as the Hensel lift of the polynomials $\bar f_0(x), \bar f_1(x)$ and $\bar f_2(x)$, respectively. Note that $f_2(x)\mid f_1(x)\mid f_0(x)\mid x^9-1$. Moreover,
$$f(x)=(x^4+5x^3+7x^2+2x+1)+2(x^3+6x^2+5x+7)+4(1)=x^4+7x^3+3x^2+4x+3.$$
Consequently, 
$$\C=\left\langle x^4+7x^3+3x^2+4x+3\right\rangle=\langle f(x)\rangle=\langle f_0(x)+2f_1(x)+2^2f_2(x)\rangle.$$
\end{example}

\begin{example}\em\label{ex:GenPolyZ27}
Let $\D$ be a $\Z_{27}$-additive cyclic code of length $5$ with generator matrix 
\[
\G_{\D}=
\begin{pmatrix}
1 & 0  & 0  & 0  & 2\\
0  & 1 & 0  & 0  & 2\\
0  & 0  & 1 & 0  & 2\\
0  & 0  & 0  & 1 & 2\\
0  & 0  & 0  & 0  & 3
\end{pmatrix}.
\] 
We have $\T_0(\D)=\langle x+2\rangle=\langle\bar f_0(x)\rangle$, $\T_1(\D)=\langle 1\rangle=\langle\bar f_1(x)\rangle$ and $\T_2(\D)=\langle 1\rangle=\langle\bar f_2(x)\rangle$. Using the Magma computational algebra system \cite{BCP97}, we get the polynomials $f_0(x)=x+26$, $f_1(x)=1$ and $f_2(x)=1$ over $\Z_{27}$ as the Hensel lifts of the polynomials $\bar f_0(x)$, $\bar f_1(x)$ and $\bar f_2(x)$, respectively. Note that $f_2(x)\mid f_1(x)\mid f_0(x)\mid x^5-1$. Moreover,
\[
f(x)=f_0(x)+3f_1(x)+3^2f_2(x)=(x+26)+3(1)+9(1)=x+11.
\]
Consequently,
\[
\D=\langle f(x)\rangle=\langle x+11\rangle=\langle f_0(x)+3f_1(x)+3^2f_2(x)\rangle.
\]
\end{example}

Let $a(x)\in\Z_{p^i}[x]$ for $i\geq 1$. The monic reciprocal polynomial of $a(x)$, denoted by $a^{*}(x)$, is defined as $$a^{*}(x)=a(0)^{-1}x^{\deg a(x)}a(x^{-1}).$$

\begin{proposition}\label{prop:GenDual}
Let $\C=\langle f_0(x)+pf_1(x)+\dots+p^{s-1}f_{s-1}(x)\rangle$ be a $\mathbb{Z}_{p^s}$-additive cyclic code of length $n$, where $f_{s-1}(x)\mid f_{s-2}(x)\mid \dots\mid f_0(x)\mid x^{n}-1$. Then, 
\[
\C^\perp=\left\langle\Big(\tfrac{x^n-1}{f_{s-1}(x)}\Big)^*+
p\Big(\tfrac{x^n-1}{f_{s-2}(x)}\Big)^*+\dots+
p^{s-1}\Big(\tfrac{x^n-1}{f_{0}(x)}\Big)^*\right\rangle.
\]
\end{proposition}
\begin{proof}
    The result follows directly from \cite[Theorem~4.2]{KL97}, upon applying the change of notation introduced in Corollary~3.5 of the same reference.
\end{proof}

\section{Generator polynomials of $\zpzps$-additive cyclic codes}
\label{sec:GenPoly} 

In this section, we generalize the known results of $\zps$-additive cyclic code to $\zpzps$-additive cyclic codes. Similar results for $\Z_{p^r}\Z_{p^s}$-additive cyclic and $\Z_{p^r}\Z_{p^s}\Z_{p^t}$-additive cyclic codes were established in \cite{BFT18-2} and \cite{MK24}, respectively.
%We first recall some standard results on cyclic codes over $\mathbb{Z}_{p^s}$ that will be used to establish the structure of the generator polynomials in the mixed-alphabet setting.

Let $\vu=(\vu_1\mid\vu_2\mid\cdots\mid\vu_s)$ be an element in $\zpa$. Define the right block cyclic shift of $\vu$ by
$$ \tau(\vu)=\left(\tau_{\alpha_1}(\vu_1) \mid\tau_{\alpha_2}(\vu_2) \mid\ldots \mid\tau_{\alpha_s}(\vu_s)\right),$$
where $\vu_i=(u_{i,1},\ldots,u_{i,\alpha_i})\in\Z_{p^i}^{\alpha_i}$ and $\tau_{\alpha_i}(\vu_i)=(u_{i,\alpha_i},u_{i,1},\ldots,u_{i,\alpha_i-1})$ for each $i\in{1,\ldots,s}$. In other words, the cyclic shift is applied simultaneously to each block, with the shift in the $i$-th block being taken modulo $\alpha_i$.
\begin{definition}\em
A $\zpzps$-additive code $\C$ is called $\zpzps$-additive cyclic code if for every codeword $\mathbf c$, its right block cyclic shift $\tau(\mathbf c)$ is also a codeword, or equivalently, if $\tau(\C)=\C.$
\end{definition}
Note that if $\C$ is a $\zpzps$-additive cyclic code, then the $\Z_{p^i}$-additive code $\C_{X_i}$ is also cyclic for all $i\in \{1,\dots,s\}$. An element $\vu=(\vu_1\mid\vu_2\mid\cdots\mid\vu_s)\in\zpa$ can be identified with a module element consisting of $s$ polynomials $$ \vu(x)=(u_1(x)\mid u_2(x)\mid\ldots\mid u_s(x)),$$ where $$ u_i(x)=u_{i,1}+u_{i,2}x+\cdots+u_{i,\alpha_i}x^{\alpha_i-1}\in\frac{\mathbb{Z}_{p^i}[x]}{\langle x^{\alpha_i}-1\rangle}.$$
Thus, we consider the ring $$ \R_{\boldsymbol{\alpha}}=\prod_{i=1}^{s}\frac{\mathbb{Z}_{p^i}[x]}{\langle x^{\alpha_i}-1\rangle}.$$
This identification gives a one-to-one correspondence between the elements of $\zpa$ and the elements of $\R_{\boldsymbol{\alpha}}$, where $\boldsymbol{\alpha}=(\alpha_1,\alpha_2,\ldots,\alpha_s)$.
\par
We can also write the map $\rho_i$ coefficientwise to $\mathbb{Z}_{p^i}[x]$ as $\rho_i:\mathbb{Z}_{p^s}[x]\longrightarrow\mathbb{Z}_{p^i}[x]$ which denotes the natural reduction modulo $p^i$ for all $i\in \{1,\dots,s\}$. We endow $\R_{\boldsymbol{\alpha}}$ with a $\mathbb{Z}_{p^s}[x]$-module structure by defining the operation $*$ as follows:
$$q(x) * \vu(x) = \bigl(\rho_1(q(x))u_1(x)\mid\rho_2(q(x))u_2(x)\mid\ldots\mid\rho_s(q(x))u_s(x)\bigr),$$
where $q(x) \in \Z_{p^s}[x]$, $\vu(x)=(u_1(x)\mid u_2(x)\mid\ldots\mid u_s(x))\in \R_\alpha$ and the products in the $i$-th component are computed modulo
$x^{\alpha_i}-1.$ 
Indeed, multiplication by $x$ of $\vu(x)$ corresponds precisely to the right
block cyclic shift of $\vu$ as
$$
x* (u_1(x)\mid u_2(x)\mid\ldots\mid u_s(x))=
(xu_1(x)\mid xu_2(x)\mid\ldots\mid xu_s(x)),
$$
where each component is computed modulo \(x^{\alpha_i}-1\). Consequently, if we multiply $\vu(x)$ by $x^j$, then it gives the $j$-th right block cyclic shift of the vector $\vu$, for every nonnegativeinteger $j$.\par 
From now onwards, let $\C(x)$ denote the set of all polynomial representations of the codewords of $\C$. 
\begin{definition}\em
A $\zpzps$-additive code $\C$ is a $\zpzps$-additive cyclic code if and only if $\C(x)$ is a $\mathbb{Z}_{p^s}[x]$-submodule of $\R_{\boldsymbol{\alpha}}$.
\end{definition}

Let $\C$ be a $\zpzps$-additive cyclic code. We assume that $s$ is coprime with $p$. Consider the map
$$
\begin{aligned}
\Psi_s:\C&\longrightarrow \mathbb{Z}_{p^s}[x]/\langle x^{\alpha_s}-1\rangle,\\
(u_1(x)\mid u_2(x)\mid \dots\mid u_s(x))&\mapsto u_s(x).
\end{aligned}
$$
Note that $\Psi_s$ is a module homomorphism. Moreover, $\Psi_s(\C)$ is a $\mathbb{Z}_{p^s}[x]$-submodule of $\mathbb{Z}_{p^s}[x]/\langle x^{\alpha_s}-1\rangle$, and $\ker(\Psi_s)$ is a submodule of $\C$.

By Lemmas \ref{lemma:3.1} and \ref{lemma:3.2}, we obtain the following result.
\begin{lemma}\label{lemma:CXs}
Let $\C$ be a $\zpzps$-additive cyclic code of type $\type$. Then, $\Psi_s(\C)=\C_{X_s}$ is a cyclic code over $\Z_{p^s}$ of length $\alpha_s$. Moreover, $$\C_{X_s}=\langle f_s(x)\rangle=\langle f_{s,0}(x)+pf_{s,1}(x)+\dots+p^{s-1}f_{s,s-1}(x)\rangle,$$ where $f_{s,i}(x) \in \Z_{p^s}[x]$  and $f_{s,s-1}(x)\mid f_{s,s-2}(x)\mid \dots\mid f_{s,0}(x)\mid (x^{\alpha_s}-1)$.
\end{lemma}

\begin{lemma}\label{lemma:noMonic} 
Let $\C$ be a $\zpzps$-additive cyclic code of type $\type$. For any $1\le j\le s-1$ and any $c(x)\in \C_{X_j}=\langle f_j(x)\rangle$ with $f_j(x)\neq0$ and $\deg(c(x))\ge\deg(f_j(x))$, there exist $\lambda(x),\rho(x)\in\mathbb{Z}_{p^j}[x]$ with $\deg(\rho(x))<\deg(f_j(x))$ such that $c(x)=\lambda(x)f_j(x)+\rho(x)$.
\end{lemma}

\begin{proof} We have that $\C_{X_j}=\langle f_j(x)\rangle=\{q(x)f_j(x):q(x)\in\mathbb{Z}_{p^j}[x]/\langle x^{\alpha_j}-1\rangle\}$. Note that the polynomial $f_j(x)$ need not be monic, since each $f_{j,q}(x)$ is a monic divisor of $x^{\alpha_j}-1$, possibly equal to $x^{\alpha_j}-1$ itself, which reduces to $0$ in $\mathbb{Z}_{p^j}[x]/\langle x^{\alpha_j}-1\rangle$. So the leading terms of $f_j(x)$ can cancel. Precisely, let $m_j\in\{0,1,\ldots,j-1\}$ be maximal such that $f_{j,0}(x)=\cdots=f_{j,m_j-1}(x)=x^{\alpha_j}-1$, an empty condition if $m_j=0$, and set
\[
  f_j'(x)=f_{j,m_j}(x)+pf_{j,m_j+1}(x)+\cdots+p^{j-1-m_j}f_{j,j-1}(x)\in\mathbb{Z}_{p^j}[x].
\]
Working modulo $x^{\alpha_j}-1$, the first $m_j$ summands of $f_j(x)$ vanish, so $f_j(x)\equiv p^{m_j}f_j'(x)$. Since $f_{j,m_j}(x)$ is monic and $\deg(f_{j,m_j+k}(x))\le\deg (f_{j,m_j}(x))$ for every $k\ge0$, the coefficient of $x^{\deg(f_{j,m_j}(x))}$ in $f_j'(x)$ is $1+pu\equiv1\pmod p$ for some $u\in\Z_{p^j}$. Hence, the leading coefficient of $f_j'(x)$ is a unit in $\Z_{p^j}$. In particular $\deg(f_j'(x))=\deg(f_{j,m_j}(x))=\deg(f_j(x))$, and $f_j(x)$ itself is monic exactly when $m_j=0$.\par
Therefore, we have that $f_j(x)=p^{m_j}f_j'(x)$ and every $c(x)\in \C_{X_j}$ has the form $c(x)=p^{m_j}c'(x)$ with $c'(x)=q(x)f_j'(x)\in\langle f_j'(x)\rangle$. As $f_j'(x)$ has unit leading coefficient, ordinary division with remainder applies in $\mathbb{Z}_{p^j}[x]$, i.e, $c'(x)=\lambda(x)f_j'(x)+\rho'(x)$ with $\deg(\rho'(x))<\deg(f_j'(x))=\deg(f_j(x))$. Multiplying by $p^{m_j}$, we have that
\[
  c(x)=p^{m_j}c'(x)=\lambda(x)\,p^{m_j}f_j'(x)+p^{m_j}\rho'(x)=\lambda(x)f_j(x)+\rho(x),
\]
with $\rho(x)=p^{m_j}\rho'(x)$ satisfying $\deg(\rho(x))\leq\deg(\rho'(x))<\deg(f_j(x))$. 
\end{proof}

\begin{theorem}\label{theorem:genPoly} 
Let $\C$ be a $\zpzps$-additive cyclic code of type $\type$. Then, $\C=\langle \vg_1(x), \vg_2(x),\dots, \vg_s(x) \rangle,$ where 
$$\vg_i(x)=(\ell_{i,1}(x)\mid \dots\mid \ell_{i,i-1}(x)\mid f_i(x)\mid 0\mid\dots\mid 0) \in \R_{\boldsymbol{\alpha}}
$$
such that, for $1\leq j<i\leq s$,
\begin{enumerate}
    \item $f_i(x)$ is considered as ${x^{\alpha_i}-1}\in \Z_{p^i}[x]$ if $f_i(x)=0$, 
    \item $f_i(x)=f_{i,0}(x)+pf_{i,1}(x)+\cdots+p^{i-1}f_{i,i-1}(x)\in \frac{\mathbb{Z}_{p^i}[x]}
     {\langle x^{\alpha_i}-1\rangle}$ with $$f_{i,i-1}(x)\mid f_{i,i-2}(x)\mid \dots \mid f_{i,0}(x) \mid x^{\alpha_i}-1,$$
    \item $\ell_{i,j}(x) \in  \frac{\mathbb{Z}_{p^j}[x]}{\langle x^{\alpha_j}-1\rangle}$ with  $i\geq 2$, and 
    $ \deg(\ell_{i,j}(x))<\deg(f_j(x))$.
\end{enumerate}
In particular, $\vg_1(x)=(f_1(x)\mid 0\mid\dots\mid 0)$, $\vg_2(x)=(\ell_{2,1}(x)\mid f_2(x)\mid 0 \mid \dots\mid 0)$ and so on, with $\vg_s(x)=(\ell_{s,1}(x)\mid \dots\mid \ell_{s,s-1}(x)\mid f_s(x))$.
\end{theorem}
\begin{proof}
Let $\C$ be a $\zpzps$-additive cyclic code. We prove the theorem by induction on $s\geq 2$. If $s=2$ or $s=3$, the statement is true and the generator polynomials are given as in \cite[Proposition 4.4]{BFT18-2} or \cite[Theorem 3.1]{MK24}, respectively.\par 
Assume the statement is true for any $\Z_p\Z_{p^2}\dots\Z_{p^{s-1}}$-additive cyclic code. Let $\C$ be a $\zpzps$-additive code of type $\type$. By Lemma \ref{lemma:CXs}, we have that $\Psi_s(\C)=\C_{X_s}=\langle f_s(x)\rangle$, where $f_s(x)=f_{s,0}(x)+pf_{s,1}(x)+\cdots+p^{s-1}f_{s,s-1}(x)\in \mathbb{Z}_{p^s}[x]/\langle x^{\alpha_s}-1\rangle$ with $f_{s,s-1}(x)\mid f_{s,s-2}(x)\mid \dots \mid f_{s,0}(x) \mid x^{\alpha_s}-1$. We consider $\C_0=\ker(\Psi_s)$, i.e.,  $$\C_0
=
\left\{
(h_1(x)\mid h_2(x)\mid\dots\mid h_{s-1}(x)\mid 0)\in \C:
h_i(x)\in\mathbb{Z}_{p^i}[x]/\langle x^{\alpha_i}-1\rangle, 1\leq i\leq s-1\right\}.
$$
We have that $(\C_0)_{X_1\cup\dots\cup X_{s-1}}$ is a $\Z_p\Z_{p^2}\dots\Z_{p^{s-1}}$-additive cyclic code in $\R_{\boldsymbol{\alpha'}}=\prod_{i=1}^{s-1}
\frac{\mathbb{Z}_{p^i}[x]}{\langle x^{\alpha_i}-1\rangle}$. 
Hence, by the induction hypothesis for $(\C_0)_{X_1\cup\dots\cup X_{s-1}}$, we have that $(\C_0)_{X_1\cup\dots\cup X_{s-1}}=\langle \vg'_1(x), \vg'_2(x),\dots, \vg'_{s-1}(x)\rangle,$ where $$\vg'_i(x)=(\ell_{i,1}(x)\mid \dots\mid \ell_{i,i-1}(x)\mid f_i(x)\mid 0\mid\dots\mid 0) \in \R_{\boldsymbol{\alpha'}}$$ such that, for $1\le j< i \le s-1$,
\begin{enumerate}
    \item $f_i(x)=f_{i,0}(x)+pf_{i,1}(x)+\cdots+p^{i-1}f_{i,i-1}(x)\in \frac{\mathbb{Z}_{p^i}[x]}{\langle x^{\alpha_i}-1\rangle}$, with $$f_{i,i-1}(x)\mid f_{i,i-2}(x)\mid \dots \mid f_{i,0}(x) \mid x^{\alpha_i}-1,$$
    \item $\ell_{i,j}(x) \in  \frac{\mathbb{Z}_{p^j}[x]}{\langle x^{\alpha_j}-1\rangle}$, with $i\geq 2$ and $\deg(\ell_{i,j}(x))<\deg(f_j(x))$.
    \end{enumerate}
Thus, $\C_0=\ker(\Psi_s)=\langle \vg_1(x), \vg_2(x),\dots, \vg_{s-1}(x) \rangle,$ where $\vg_i(x)=(\vg_i'(x)\mid 0)$ for $1\leq i\leq s-1$, and these generators satisfy the conditions in the statement. 

By the first isomorphism theorem, we have $$\frac{\C}{\ker(\Psi_s)} \cong \Psi_s(\C)=\langle f_s(x)\rangle.$$ 
Now, let $\vc(x)= (\ell'_{s,1}(x)\mid\dots\mid\ell'_{s,s-1}(x)\mid f_s(x))\in \C$ for some $\ell'_{s,i}(x)\in\Z_{p^i}[x]$, $1\leq i\leq s-1$. Since $\Psi_s(\vc(x))=f_s(x)$ and $\Psi_s(\C)=\langle f_s(x)\rangle$, for every $\vw(x)\in\C$ there exists a polynomial $q(x)$ such that
$
\Psi_s(\vw(x))=q(x)f_s(x)=\Psi_s(q(x)*\vc(x)).
$
Hence $\vw(x)-q(x)*\vc(x)\in\ker(\Psi_s)=\langle \vg_1(x),\dots,\vg_{s-1}(x)\rangle$.
 Therefore, 
$$\C=\langle \vg_1(x), \vg_2(x),\dots, \vg_{s-1}(x), \vc(x) \rangle.$$
%$$\C=\langle g_1(x), g_2(x),\dots,(\ell'_{s,1}(x)\mid\dots\mid\ell'_{s,s-1}(x)\mid f_s(x))\rangle.$$
If $\deg(\ell'_{s,j}(x))<\deg(f_j(x))$ for all $1\leq j\leq s-1$, then we set $\ell_{s,j}(x)=\ell'_{s,j}(x)$. 
In this case, we can take $\vg_s(x)=\vc(x)$, and the generator polynomials $\vg_1(x), \vg_2(x),\dots, \vg_{s-1}(x), \vg_s(x)$ satisfy the conditions given in the statement. 

Otherwise, let $r$ be the largest index $j$, $1\leq j\leq s-1$, such that $\deg(\ell'_{s,j}(x))\geq \deg(f_j(x))$ and set $\ell_{s,j}(x)=\ell'_{s,j}(x)$ for all $r+1\le j\le s-1$. Note that $\vc(x)=(\ell'_{s,1}(x)\mid\dots\mid  \ell'_{s,r-1}(x) \mid\ell'_{s,r}(x)\mid\ell_{s,r+1}(x)\mid\dots\mid \ell_{s,s-1}(x)\mid f_s(x))$. 
% {\color{red}Since $\deg(\ell'_{s,r}(x))\ge \deg(f_r(x))$ and $f_r(x)$ is monic% or $f(x)=p^{s-o(f(x))}f'(x)$ where $f'(x)$ is monic
% , polynomial division in $\Z_{p^r}[x]$ yields polynomials $\lambda_r(x),\ell_{s,r}(x)\in\Z_{p^r}[x]$ such that 
% $$
% \ell'_{s,r}(x)=\lambda_r(x)f_r(x)+\ell_{s,r}(x),$$
% where $\deg(\ell_{s,r}(x))<\deg(f_r(x))$.}
Since
$\ell'_{s,r}(x)\in \C_{X_r}=\langle f_r(x)\rangle$ and $\deg(\ell'_{s,r}(x))\ge\deg(f_r(x))$, by Lemma~\ref{lemma:noMonic}, there exist polynomials
$\lambda_r(x),\ell_{s,r}(x)\in\mathbb{Z}_{p^r}[x]$ such that
\[
  \ell'_{s,r}(x)=\lambda_r(x)f_r(x)+\ell_{s,r}(x),
\]
where $\deg(\ell_{s,r}(x))<\deg(f_r(x))$.

Define $\bar{\lambda}_r(x) \in \Z_{p^s}[x]$ to be the polynomial obtained by considering each coefficient in $\lambda_r(x)$ as its natural representative in $\mathbb Z_{p^s}$. Then we have $\vc_r(x)$ such that 
%Define $\ell_{s,i}(x)=\ell'_{s,i}(x)-x^jf_s(x)$ and $c_{i-1}(x)=(\ell'_{s,1}(x)\mid\dots\mid\ell'_{s,i-1}(x)\mid\ell_{s,i}(x)\mid\dots\mid \ell_{s,s-1}(x)\mid f_s(x))$. Then,
\begin{align*}
& \vc(x)-\bar{\lambda}_r(x) * \vg_r(x)\\
&=(\ell'_{s,1}(x)\mid\dots\mid\ell'_{s,r-1}(x)\mid\ell'_{s,r}(x)\mid\ell_{s,r+1}(x)\mid\dots\mid \ell_{s,s-1}(x)\mid f_s(x))-\bar{\lambda}_r(x)* \vg_r(x)\\
&=(\ell''_{s,1}(x)\mid\dots\mid\ell''_{s,r-1}(x)\mid\ell_{s,r}(x)\mid\ell_{s,r+1}(x)\mid\dots\mid\ell_{s,s-1}(x)\mid f_s(x))=\vc_r(x).
\end{align*}
Note that, since $\vg_r(x)=(\ell_{r,1}(x)\mid\dots\mid\ell_{r,r-1}(x)\mid f_r(x)\mid0\mid\dots\mid0)$, the polynomial $\bar{\lambda}_r(x)* \vg_r(x)$ has zero components in all positions greater than $r$. Hence, subtracting $\bar{\lambda}_r(x)* \vg_r(x)$ does not change any of the components $\ell_{s,r+1}(x),\dots,\ell_{s,s-1}(x)$ that have already been adjusted. Moreover, since $\vc(x)\in \C$ and $\bar{\lambda}_r(x) * \vg_r(x)\in \C$, it follows that $$\C=\langle \vg_1(x), \vg_2(x), \dots, \vg_{s-1}(x), \vc_r(x)\rangle.$$
We now repeat the same process. Let $k$ be the largest index $j$, $1\leq j\leq r-1$, such that $\deg(\ell''_{s,j}(x))\ge \deg(f_j(x))$ and set $\ell_{s,j}(x)=\ell''_{s,j}(x)$ for all $k+1\leq j\leq r-1$. Note that $\vc_r(x)=(\ell''_{s,1}(x)\mid\dots\mid\ell''_{s,k}(x)\mid\ell_{s,k+1}(x)\mid\dots\mid\ell_{s,s-1}(x)\mid f_s(x))$. Now, define $\lambda_k(x)$ and $\ell_{s,k}(x)$ as before, and we have $\ell_{s,k}(x)=\ell''_{s,k}(x)-\lambda_k(x) f_k(x)$ and $\vc_k(x)=\vc_r(x)-\bar\lambda_k(x) * \vg_k(x)=(\ell'''_{s,1}(x)\mid\dots\mid\ell'''_{s,k-1}(x)\mid\ell_{s,k}(x)\mid\ell_{s,k+1}(x)\mid\dots\mid\ell_{s,s-1}(x)\mid f_s(x))$.  Again, subtracting $\bar{\lambda}_k(x)* \vg_k(x)$ does not change any of the components $\ell_{s,k+1}(x),\dots,\ell_{s,s-1}(x)$ that have already been adjusted. Moreover, as before, $$\C=\langle \vg_1(x), \vg_2(x), \dots, \vg_{s-1}(x), \vc_k(x)\rangle.$$
We continue this process until we obtain $$\C=\left\langle \vg_1(x), \vg_2(x),\dots, \vg_{s-1}(x), (\ell_{s,1}(x)\mid\cdots\mid\ell_{s,s-1}(x)\mid f_s(x))\right\rangle,$$ where $\deg(\ell_{s,j}(x))<\deg(f_j(x))$, for $1\leq j\leq s-1$. This completes the proof.
\end{proof}

\begin{lemma}
   Let $\C=\langle \vg_1(x), \vg_2(x),\dots, \vg_s(x) \rangle$ be a $\zpzps$-additive cyclic code as given in Theorem~\ref{theorem:genPoly}. If we define the polynomials $k_i(x)$ recursively as follows: $$k_s(x)=\frac{x^{\alpha_s}-1}{f_{s,s-1}(x)},$$ and for $i\in \{s-1,\dots,1\}$, $k_i(x)$ satisfies $$k_i(x)f_i(x) = k_s(x)\ell_{s,i}(x)-\sum_{j=i+1}^{s-1} k_j(x)\ell_{j,i}(x) \in\Z_{p^i}[x].$$ Then, we may assume that $$f_i(x)\mid k_s(x)\ell_{s,i}(x)-\sum_{j=i+1}^{s-1} k_j(x)\ell_{j,i}(x) \textrm{ over } \Z_{p^i}[x], \textrm{ for } i \in \{1,2,\ldots,s-1\}.$$
\end{lemma}
\begin{proof}
We prove the result by successively eliminating the last component of the generator polynomials. By Theorem~\ref{theorem:genPoly} and the definition of $\Psi_s$, we have that $\ker(\Psi_s)=\langle \vg_1(x), \vg_2(x), \dots, \vg_{s-1}(x)\rangle$, where $\vg_i(x)=(\ell_{i,1}(x)\mid\dots\mid\ell_{i,i-1}(x)\mid f_i(x)\mid 0\mid\dots\mid 0)$, and $f_i(x)=f_{i,0}(x)+pf_{i,1}(x)+\cdots+p^{i-1}f_{i,i-1}(x)\in \frac{\mathbb{Z}_{p^i}[x]}{\langle x^{\alpha_i}-1\rangle}$ with $f_{i,i-1}(x)\mid f_{i,i-2}(x)\mid \dots \mid f_{i,0}(x) \mid x^{\alpha_i}-1,$ for $1\leq i\leq s-1$. Since $f_{s,s-1}(x)\mid x^{\alpha_s}-1$, we define
$$ k_s(x)=\frac{x^{\alpha_s}-1}{f_{s,s-1}(x)}.$$
Since $f_s(x)=f_{s,0}(x)+pf_{s,1}(x)+\cdots+p^{s-1}f_{s,s-1}(x)$ and, for all $0\leq t\leq s-1$, $f_{s,s-1}(x)\mid f_{s,t}(x)$, there exist polynomials $q_t(x)$ such that $ f_{s,t}(x)=f_{s,s-1}(x)q_t(x)$. Hence $$k_s(x)f_{s,t}(x)=\frac{x^{\alpha_s}-1}{f_{s,s-1}(x)}f_{s,s-1}(x)q_t(x)=(x^{\alpha_s}-1)q_t(x).$$ 
Therefore, $k_s(x)f_s(x)=(x^{\alpha_s}-1)(q_0(x)+pq_1(x)+\dots+p^{s-1}q_{s-1}(x)) \equiv 0 \pmod{x^{\alpha_s}-1}$. Consequently,
\begin{align*}
k_s(x)* \vg_s(x)&=\bigl(k_s(x)\ell_{s,1}(x)\mid\dots\mid k_s(x)\ell_{s,s-1}(x)\mid k_s(x)f_s(x)\bigr)\\
&=\bigl(k_s(x)\ell_{s,1}(x)\mid\dots\mid k_s(x)\ell_{s,s-1}(x)\mid 0\bigr).
\end{align*}
Thus, the $s$-th component of $k_s(x) * \vg_s(x)$; that is, $(k_s(x) * \vg_s(x))_{X_s}$, is zero.

Now we remove the remaining components successively. We start by eliminating the term $k_s(x)\ell_{s,s-1}(x)$. Since the $(s-1)$-th component of every element of $\langle \vg_1(x),\dots, \vg_{s-1}(x)\rangle$ belongs to the cyclic code generated by $f_{s-1}(x)$, we have $f_{s-1}(x)\mid k_s(x)\ell_{s,s-1}(x)$. Hence there exists a polynomial $k_{s-1}(x)$ such that
$$k_{s-1}(x)f_{s-1}(x)=k_s(x)\ell_{s,s-1}(x)\in\Z_{p^{s-1}}[x].$$
Now, subtracting $k_{s-1}(x) * \vg_{s-1}(x)$ from $k_s(x)*\vg_s(x)$ eliminates the $(s-1)$-th component, and we obtain 
\begin{align*}
&k_s(x)* \vg_s(x)-k_{s-1}(x)* \vg_{s-1}(x)\\
&=\bigl(k_s(x)\ell_{s,1}(x)-k_{s-1}(x)\ell_{s-1,1}(x)\mid\dots\mid k_s(x)\ell_{s,s-2}(x)-k_{s-1}(x)\ell_{s-1,s-2}(x)\mid0\mid0\bigr).
\end{align*}
This codeword belongs to $\langle \vg_1(x),\dots, \vg_{s-2}(x)\rangle $, so its $(s-2)$-th component is generated by $f_{s-2}(x)$. Therefore, $f_{s-2}(x)\mid (k_s(x)\ell_{s,s-2}(x)-k_{s-1}(x)\ell_{s-1,s-2}(x))$. Hence there exists a polynomial $k_{s-2}(x)$ such that 
$$k_{s-2}(x)f_{s-2}(x)=k_s(x)\ell_{s,s-2}(x)-k_{s-1}(x)\ell_{s-1,s-2}(x)\in\Z_{p^{s-2}}[x].$$
Subtracting $k_{s-2}(x)* \vg_{s-2}(x)$ from $k_s(x)*\vg_s(x)-k_{s-1}(x) *\vg_{s-1}(x)$ eliminates the $(s-2)$-th component. The same argument can now be continued inductively. More generally, suppose that the components $s,s-1,\ldots,i+1$ have already been eliminated.  Then we have the $i$-th
component as
\begin{align*}
    &k_s(x)\ell_{s,i}(x)-k_{s-1}(x)\ell_{s-1,i}(x)-k_{s-2}(x)\ell_{s-2,i}(x)-\cdots-k_{i+1}(x)\ell_{i+1,i}(x)\\
    &=k_s(x)\ell_{s,i}(x)
-\sum_{j=i+1}^{s-1}k_j(x)\ell_{j,i}(x).
\end{align*}
Again, since the codeword belongs to $\langle \vg_1(x),\dots, \vg_{i}(x)\rangle$, the above $i$-th component belongs to the cyclic code generated by $f_i(x)$ and hence 
\[f_i(x)\mid k_s(x)\ell_{s,i}(x)-\sum_{j=i+1}^{s-1}k_j(x)\ell_{j,i}(x) \textrm{ over } \Z_{p^i}[x].\]
Therefore, there exists a polynomial $k_i(x)$ such that
\begin{equation}\label{eq:RelDivisibility}k_i(x)f_i(x)=k_s(x)\ell_{s,i}(x)-\sum_{j=i+1}^{s-1}k_j(x)\ell_{j,i}(x)\in\Z_{p^i}[x].\end{equation}
Subtracting $k_i(x)* \vg_i(x)$ eliminates the $i$-th component. Proceeding successively in this way, we determine the polynomials $k_i(x)$ for $i\in\{s-1,\ldots,1\}$ satisfying (\ref{eq:RelDivisibility}).
%\[k_i(x)f_i(x)=k_s(x)\ell_{s,i}(x)-\sum_{j=i+1}^{s-1}k_j(x)\ell_{j,i}(x)\pmod{p^i}.\]
After the final step, all components of $k_s(x)* \vg_s(x)-\sum_{j=1}^{s-1}k_j(x)*\vg_j(x)$ are zero. This completes the proof. 
%{\color{red}This implies that 
%\[k_s(x)* \vg_s(x)=\sum_{j=1}^{s-1}k_j(x)* \vg_j(x).\]
%Therefore, we get the required divisibility conditions as
%\[f_i(x)\mid k_s(x)\ell_{s,i}(x)-\sum_{j=i+1}^{s-1} k_j(x)\ell_{j,i}(x)\pmod{p^i}, \textrm{ for } i=1,2,\ldots,s-1.\]}
\end{proof}

Let $\C$ be a $\zpzps$-additive cyclic code. Algorithm~\ref{alg:GeneratorPolynomialsRecursive} constructs the generator polynomials $\vg_1(x),\ldots, \vg_s(x)$ such that $\C =\langle \vg_1(x),\ldots, \vg_s(x) \rangle$ as given in Theorem~\ref{theorem:genPoly}.

\begin{algorithm}[ht!]
    \caption{Given a $\mathbb{Z}_p\mathbb{Z}_{p^2}\cdots\mathbb{Z}_{p^s}$-additive cyclic code $\C\subseteq\zpa$, compute the generator polynomials $\vg_1(x),\ldots, \vg_s(x)$ such that $\C =\langle \vg_1(x),\ldots, \vg_s(x) \rangle$ as given in Theorem~\ref{theorem:genPoly}.}
    \label{alg:GeneratorPolynomialsRecursive}
    \begin{algorithmic}[1]
        \REQUIRE \hspace{-2.5pt}A $\mathbb{Z}_p\mathbb{Z}_{p^2}\cdots\mathbb{Z}_{p^s}$-additive cyclic code
        $\C\subseteq\mathbb{Z}_p^{\alpha_1}\times\cdots\times\mathbb{Z}_{p^s}^{\alpha_s}$,
        with $s\geq 2$
        %$\alpha_i$ odd for all $i$
        \vspace{0.5em}
        \STATE Define two empty sequences $\mathcal{G} := []$ and $\mathcal{F} := []$
        \vspace{0.5em}
        \IF{$s=1$}
            \STATE Apply Algorithm~\ref{alg:ZpsCyclicGeneratorPolynomial} to $\C$
            and obtain  $[f_{1,0}(x)]$ and $f_1(x)=f_{1,0}(x)$            
            \STATE Define
            $\vg_1(x):= ( f_1(x) )$
            \STATE Append $[f_{1,0}(x)]$ to $\mathcal{F}$ and $\vg_1(x)$ to $\mathcal{G}$            
            \RETURN The sequences $\mathcal{G}$ and $\mathcal{F}$
        \ENDIF

        \vspace{0.5em}
        \STATE Define $\C_0:=\ker(\Psi_s)$, where $\Psi_s:\C\longrightarrow\mathbb{Z}_{p^s}^{\alpha_s}$
        is the projection onto $X_s$
        
        \STATE Apply Algorithm~\ref{alg:GeneratorPolynomialsRecursive} to $(\C_0)_{X_1\cup\dots\cup X_{s-1}}$ and obtain $\mathcal{G}$ and $\mathcal{F}$
        \STATE For each $\vg(x) \in \mathcal{G}$, define $\vg(x):=(\vg(x), 0)$ 

        \vspace{0.5em}
        \STATE Define
        $\C_{X_s}:=\Psi_s(\C)$
        
        \STATE Apply Algorithm~\ref{alg:ZpsCyclicGeneratorPolynomial} to $\C_{X_s}$
        and obtain $[f_{s,0}(x),f_{s,1}(x),\dots,f_{s,s-1}(x)]$  and $f_s(x)$
        \STATE Append $[f_{s,0}(x),f_{s,1}(x),\ldots,f_{s,s-1}(x)]$ to $\mathcal{F}$

        \vspace{0.5em}
        \STATE Choose
        $\vc(x)=(\ell'_{s,1}(x)\mid\cdots\mid
        \ell'_{s,s-1}(x)\mid f_s(x))\in\C$
        such that
        $\Psi_s(\vc(x))=f_s(x)$

        \FOR{$j:=s-1,\dots,1$}
            \STATE Find $\lambda_j(x)$  and
            $\ell_{s,j}(x)$ over $\Z_{p^j}$ such that $\ell'_{s,j}(x)=f_j(x) \lambda_j(x) + \ell_{s,j}(x)$  and 
            $\deg(\ell_{s,j}(x))<\deg(f_j(x))$
            
            \STATE Compute
            $\lambda'_j(x)$
            by taking the coefficients of $\lambda_j(x)$
            over  $\mathbb{Z}_{p^s}$
            
            \STATE Define $\vc(x):=\vc(x)-\lambda'_j(x)\star\vg_j(x)$, where $\vg_j(x)=\mathcal{G}[j]$
        \ENDFOR
        
        \STATE Define $\vg_s(x):= \vc(x)=(\ell_{s,1}(x)\mid\cdots\mid \ell_{s,s-1}(x)\mid f_s(x))$        
        \STATE Append $\vg_s(x)$ to $\mathcal{G}$
        
        %\STATE Append $[\ell_{s,1}(x),\cdots,\ell_{s,s-1}(x)]$ to $\mathcal{L}$    
        \vspace{0.5em}
        \RETURN The sequences $\mathcal{G}$ and $\mathcal{F}$
    \end{algorithmic}
\end{algorithm}

\begin{example}\em\label{ex:GenPolyZ3Z9}
Let $\C'$ be a $\Z_3\Z_9$-additive cyclic code of type $(4,2;2,1)$ with generator matrix 
\[
\G_{\C'}=
\left(
\begin{array}{cccc|cc}
1 & 0 & 0 & 2 & 1 & 8\\
0 & 1 & 0 & 2 & 0 & 0\\
0 & 0 & 1 & 2 & 1 & 8\\
0 & 0 & 0 & 0 & 3 & 6
\end{array}
\right).
\]

First, consider the projection map $\Psi_2:\C'\longrightarrow\Z_9^2$ onto the second coordinate block. We obtain $(\C')_{X_2}=\Psi_2(\C')=\langle x+8\rangle$ and hence
\begin{align*}
    \T_0((\C')_{X_2})
    &=\langle x+2\rangle
    =\langle\bar f_{2,0}(x)\rangle,\\
    \T_1((\C')_{X_2})
    &=\langle x+2\rangle
    =\langle\bar f_{2,1}(x)\rangle.
\end{align*}
Using the Magma computational algebra system \cite{BCP97}, we get the polynomials $f_{2,0}(x)=x+8$ and $f_{2,1}(x)=x+8$ over $\Z_9$ as the Hensel lifts of $\bar f_{2,0}(x)$ and $\bar f_{2,1}(x)$, respectively. Moreover,
\[
f_2(x)=f_{2,0}(x)+3f_{2,1}(x)
=(x+8)+3(x+8)=4x+5.
\]
Next, consider $\C'_0=\ker(\Psi_2)$. We obtain $\C'_0=\langle(x^2+2\mid 0)\rangle$. Thus, $(\C'_0)_{X_1}=\langle x^2+2\rangle\subseteq\Z_3[x]/\langle x^4-1\rangle$. Therefore, $f_1(x)=f_{1,0}(x)=x^2+2$.\par
We now determine the second generator polynomial. Consider
\[
\vc(x)=4\ast(x+2\mid x+8)
=(x+2\mid 4x+5)\in\C'.
\]
Clearly, $\Psi_2(\vc(x))=f_2(x)=4x+5$. The first component of $\vc(x)$ is $\ell'_{2,1}(x)=x+2$. Since $\deg(\ell'_{2,1}(x))=1<2=\deg(f_1(x))$, we have $\ell_{2,1}(x)=\ell'_{2,1}(x)$ and $\vg_2(x)=(x+2\mid 4x+5)$. Consequently, Algorithm~\ref{alg:GeneratorPolynomialsRecursive} returns the sequences
\[
\mathcal{G}=\left[(x^2+2\mid 0),(x+2\mid 4x+5)\right]
\]
and
\[
\mathcal{F}=\left[[x^2+2],\ [x+8,x+8]\right].
\]
\end{example}

\begin{example}\em\label{ex:GenPolyZ3Z9Z27}
Let $\C$ be a $\Z_3\Z_9\Z_{27}$-additive cyclic code of type $(4,2,5;2,2,4)$ with generator matrix 
\[\G_{\C}=
\left(
\begin{array}{cccc|cc|ccccc}
1 & 0 & 0 & 0 & 1 & 0 & 0 & 0  & 0  & 0  & 12\\
0 & 1 & 0 & 0 & 0 & 1 & 0 & 0  & 0  & 0  & 12\\
0 & 0 & 1 & 0 & 1 & 0 & 0  & 0  & 0 & 0  & 12\\
0 & 0 & 0 & 1 & 0 & 1 & 0  & 0  & 0  & 0 & 12\\
0 & 0 & 0 & 0 & 3 & 0 & 0  & 0  & 0  & 0  & 9\\
0 & 0 & 0 & 0 & 0 & 3 & 0 & 0  & 0  & 0  & 9\\
0 & 0 & 0 & 0 & 0 & 0 & 1  & 0 & 0  & 0  & 26\\
0 & 0 & 0 & 0 & 0 & 0 & 0  & 1 & 0  & 0  & 26\\
0 & 0 & 0 & 0 & 0 & 0 & 0  & 0 & 1  & 0  & 26\\
0 & 0 & 0 & 0 & 0 & 0 & 0  & 0  & 0 & 1  & 26
\end{array}
\right).
\]
First, consider the projection map $\Psi_3:\C\longrightarrow\Z_{27}^5$ onto the third coordinate block. We obtain that $\C_{X_3}=\Psi_3(\C)$ is the $\Z_{27}$-additive cyclic code $\D$ considered in Example~\ref{ex:GenPolyZ27}. Thus, by Example~\ref{ex:GenPolyZ27}, we have $f_{3,0}(x)=x+26$, $f_{3,1}(x)=1$ and $f_{3,2}(x)=1$. Moreover,
\[f_3(x)=f_{3,0}(x)+3f_{3,1}(x)+3^2f_{3,2}(x)=(x+26)+3+9=x+11.
\]
Next, consider $\C_0=\ker(\Psi_3)$. We obtain $\C_0=\langle(x+2\mid x+8\mid0)\rangle$. Thus, $(\C_0)_{X_1\cup X_2}$ is the $\Z_3\Z_9$-additive cyclic code $\C'$ considered in Example~\ref{ex:GenPolyZ3Z9}. Applying Algorithm~\ref{alg:GeneratorPolynomialsRecursive} recursively to $(\C_0)_{X_1\cup X_2}$, by Example~\ref{ex:GenPolyZ3Z9}, we obtain the sequences $\mathcal{G}_0=\left[(x^2+2\mid0),(x+2\mid4x+5)\right]$ and $\mathcal{F}_0=\left[[x^2+2],\ [x+8,x+8]\right]$. Hence, the first two generator polynomials of $\C$ are $\vg_1(x)=(x^2+2\mid0\mid0)$ and $\vg_2(x)=(x+2\mid4x+5\mid0)$.\par
 We now determine the third generator polynomial. Consider the codeword
%{\color{red}$\vc(x)=(1\mid1\mid x+11)\in\C$, which corresponds to the first row of $G_{\C}$. Clearly, $\Psi_3(\vc(x))=f_3(x)=x+11$. The first two components of $\vc(x)$ are $\ell_{3,1}(x)=1$ and $\ell_{3,2}(x)=1$. Since $\deg(\ell_{3,1}(x))=0<2=\deg(f_1(x))$ and $\deg(\ell_{3,2}(x))=0<1=\deg(f_2(x))$, we have $\vg_3(x)=(1\mid1\mid x+11)$.}
$\vc(x)=(x^2+3\mid1\mid x+11)\in\C$. Clearly, $\Psi_3(\vc(x))=f_3(x)=x+11$. The first two components of $\vc(x)$ are $\ell'_{3,1}(x)=x^2+3$ and $\ell'_{3,2}(x)=1$. We have that the largest $j\in\{1,2\}$ such that $\deg(\ell'_{3,j}(x))\geq \deg(f_j(x))$ is $r=1$, since $\deg(\ell'_{3,1}(x))=2\geq 1=\deg(f_1(x))$ and $\deg(\ell'_{3,2}(x))=0<1=\deg(f_2(x))$. Therefore, we have $\ell_{3,2}(x)=\ell'_{3,2}(x)$. Moreover, we compute $x^2+3=\ell'_{3,1}(x)=f_1(x)+1$ which implies that $\ell_{3,1}(x)=1$. Hence, $\vg_3(x)=(1\mid1\mid x+11)$. Consequently, Algorithm~\ref{alg:GeneratorPolynomialsRecursive} returns the sequences
\[\mathcal{G}=\left[(x^2+2\mid0\mid0),(x+2\mid4x+5\mid0),(1\mid1\mid x+11)\right]
\]
and
\[\mathcal{F}=\left[
[x^2+2],\ [x+8,x+8],\ [x+26,1,1]
\right].
\]
\end{example}

\begin{proposition}
Let $\C=\langle \vg_1(x),\vg_2(x),\ldots,\vg_s(x)\rangle$ be a $\zpzps$-additive cyclic code as given in Theorem~\ref{theorem:genPoly}, where $\vg_i(x)=(\ell_{i,1}(x)\mid\cdots\mid \ell_{i,i-1}(x)\mid f_i(x)\mid 0\mid\cdots\mid 0) \in\R_{\boldsymbol{\alpha}}$. Then $\C$ is separable if and only if its generator polynomials $\ell_{i,j}(x)=0$ for all $1\leq j<i\leq s$.
\end{proposition}
\begin{proof}
Suppose that $\C$ is separable. Then, $\C=\C_{X_1}\times\C_{X_2}\times\cdots\times\C_{X_s}$, where $\C_{X_i}$ is a cyclic code over $\Z_{p^i}$ of length $\alpha_i$ for every $i\in\{1,\ldots,s\}$. By Theorem~\ref{theorem:genPoly}, we can write $\C_{X_i}=\langle f_i(x)\rangle$, where $f_i(x)=f_{i,0}(x)+pf_{i,1}(x)+\cdots+p^{i-1}f_{i,i-1}(x)$ with $f_{i,i-1}(x)\mid f_{i,i-2}(x)\mid \dots \mid f_{i,0}(x) \mid x^{\alpha_i}-1$. For each $i\in\{1,\ldots,s\}$, consider $\vg_i(x)=(0\mid\cdots\mid 0\mid f_i(x)\mid 0\mid\cdots\mid 0)$. Since $\C$ is separable and $f_i(x)\in\C_{X_i}$, we have $\vg_i(x)\in\C$.\par
Now, let $\vc(x)=(c_1(x)\mid c_2(x)\mid\cdots\mid c_s(x))\in\C$. Since $c_i(x)\in\C_{X_i}=\langle f_i(x)\rangle$, there exists a polynomial $q_i(x)\in\Z_{p^i}[x]$ such that $c_i(x)=q_i(x)f_i(x) \pmod{x^{\alpha_i}-1}$ for every $i\in\{1,\ldots,s\}$. Taking a polynomial $\widetilde{q}_i(x)\in \Z_{p^s}[x]$ whose reduction modulo $p^i$ is $q_i(x)$, we have 
\[\vc(x)=\sum_{i=1}^{s}\widetilde{q}_i(x)\ast\vg_i(x).\]

Consequently, $\C=\langle\vg_1(x),\vg_2(x),\ldots,\vg_s(x)\rangle$, where $\vg_i(x)=(0\mid\cdots\mid 0\mid f_i(x)\mid 0\mid\cdots\mid 0)$. Note that $\ell_{i,j}(x)=0$ for all $1\leq j<i\leq s$ satisfies the properties given in Theorem~\ref{theorem:genPoly} since $\ell_{i,j}(x)\in  \frac{\mathbb{Z}_{p^j}[x]}{\langle x^{\alpha_j}-1\rangle}$ with  $i\geq 2$ and $ \deg(\ell_{i,j}(x))<\deg(f_j(x))$, considering $f_i(x)$ as ${x^{\alpha_i}-1}\in \Z_{p^i}[x]$ if $f_i(x)=0$.\par
Conversely, suppose that the generator polynomials of $\C$ can be chosen such that $\ell_{i,j}(x)=0$ for all $1\leq j<i\leq s$.
Then
\[\C=\left\langle(f_1(x)\mid 0\mid\cdots\mid 0), (0\mid f_2(x)\mid\cdots\mid 0),\ldots,(0\mid\cdots\mid 0\mid f_s(x))\right\rangle.\]
It follows that $\C=\langle f_1(x)\rangle\times\langle f_2(x)\rangle\times\cdots\times\langle f_s(x)\rangle$. Clearly, $\C_{X_i}=\langle f_i(x)\rangle$ for every $i\in\{1,\ldots,s\}$. Therefore, $\C=\C_{X_1}\times\C_{X_2}\times\cdots\times\C_{X_s}$. Hence $\C$ is separable.
\end{proof}

\begin{theorem}\label{the-4.9}
Let $\C=\langle\vg_1(x),\vg_2(x),\ldots,\vg_s(x)\rangle$ be a $\zpzps$-additive cyclic code as given in  Theorem~\ref{theorem:genPoly}, where $\vg_i(x)=(\ell_{i,1}(x)\mid\cdots\mid \ell_{i,i-1}(x)\mid f_i(x)\mid 0\mid\cdots\mid 0) \in\R_{\boldsymbol{\alpha}}$. Then, for each $i\in\{1,\ldots,s\}$, we have
\[\C_{X_i}=\left\langle\gcd\left(f_i(x),\ell_{i+1,i}(x),\ell_{i+2,i}(x),\ldots,\ell_{s,i}(x)\right)\right\rangle,\]
Moreover, if we define  $h_i(x)=\gcd\left(f_i(x),\ell_{i+1,i}(x),\ldots,\ell_{s,i}(x)\right)$ in the form of $h_i(x)=h_{i,0}(x)+ph_{i,1}(x)+\cdots+p^{i-1}h_{i,i-1}(x)$ satisfying $h_{i,i-1}(x)\mid h_{i,i-2}(x)\mid\cdots\mid h_{i,0} (x)\mid x^{\alpha_i}-1$, then the dual code of $\C_{X_i}$ is
\[(\C_{X_i})^\perp=\left\langle\sum_{k=0}^{i-1}p^k\left(\frac{x^{\alpha_i}-1}{h_{i,i-1-k}(x)}\right)^*\right\rangle.\]
In particular, $\C_{X_s}=\langle f_s(x)\rangle$ and $(\C_{X_s})^\perp=\left\langle\sum_{k=0}^{s-1}p^k\left(\frac{x^{\alpha_s}-1}{f_{s,s-1-k}(x)}\right)^*\right\rangle$.
\end{theorem}

\begin{proof} Let $i\in\{1,\dots,s\}$. Assume that $c_i(x)\in\C_{X_i}$ for some $i\in\{1,\ldots,s\}$. Then there exist polynomials $c_j(x)\in\mathbb{Z}_{p^j}[x]/\langle x^{\alpha_j}-1\rangle$, for $j\in\{1,\ldots,s\}\backslash\{i\}$, such that $\vc(x)=(c_1(x)\mid c_2(x)\mid\cdots\mid c_s(x))\in\C$. It follows that there exist polynomials $d_1(x),d_2(x),\ldots,d_s(x)\in\mathbb{Z}_{p^s}[x]$ such that
\begin{align*}
\vc(x) &=d_1(x)*\vg_1(x)+d_2(x)*\vg_2(x) +\cdots+d_s(x)*\vg_s(x)\\
&=d_1(x)*(f_1(x)\mid 0\mid\cdots\mid 0)+d_2(x)\ast(\ell_{2,1}(x)\mid f_2(x)\mid 0\mid\cdots\mid 0)\\
&\quad+\cdots+d_s(x)\ast(\ell_{s,1}(x)\mid\ell_{s,2}(x)\mid\cdots\mid\ell_{s,s-1}(x)\mid f_s(x)).
\end{align*}
Clearly, 
\begin{align*}
c_i(x)=\rho_i(d_i(x))f_i(x)
+\rho_i(d_{i+1}(x))\ell_{i+1,i}(x)+\cdots+\rho_i(d_s(x))\ell_{s,i}(x),
\end{align*}
where $\rho_i$ denote the natural reduction modulo $p^i$ for all $i\in \{1,\dots,s\}$. Suppose $h_i(x)=\gcd\left(f_i(x),\ell_{i+1,i}(x),\ell_{i+2,i}(x),\ldots,\ell_{s,i}(x)\right)$. Since $h_i(x)$ generates the ideal of $\mathbb{Z}_{p^i}[x]/\langle x^{\alpha_i}-1\rangle$ generated by $f_i(x),\ell_{i+1,i}(x),\ldots,\ell_{s,i}(x)$, we have $c_i(x)\in\langle h_i(x)\rangle$. Thus, we infer that
\[
\C_{X_i}\subseteq \left\langle \gcd\left(f_i(x),\ell_{i+1,i}(x), \ell_{i+2,i}(x),\ldots,\ell_{s,i}(x)\right) \right\rangle.
\]
On the other hand, there exist polynomials $\mu_i(x),\mu_{i+1}(x),\ldots,\mu_s(x)\in\mathbb{Z}_{p^i}[x]$ such that
\begin{align*}
h_i(x)=\mu_i(x)f_i(x)
+\mu_{i+1}(x)\ell_{i+1,i}(x)+\cdots+\mu_s(x)\ell_{s,i}(x).
\end{align*}
For each $j\in\{i,\ldots,s\}$, let $\widetilde{\mu}_j(x)\in\mathbb{Z}_{p^s}[x]$ be a lift of $\mu_j(x)$ such that $\rho_i(\widetilde{\mu}_j(x))=\mu_j(x)$. Consider the codeword
\[
\vw(x)=\sum_{j=i}^{s}
\widetilde{\mu}_j(x)\ast\vg_j(x)\in\C.
\]
By considering the $i$-th component of $\vw(x)$, we have
\begin{align*}
(\vw(x))_{X_i}=\mu_i(x)f_i(x)
+\sum_{j=i+1}^{s}\mu_j(x)\ell_{j,i}(x)=h_i(x).
\end{align*}
This implies that $h_i(x)\in\C_{X_i}$, and hence
\[\left\langle\gcd\left(f_i(x),\ell_{i+1,i}(x),\ell_{i+2,i}(x),\ldots,\ell_{s,i}(x)\right)\right\rangle\subseteq\C_{X_i}.
\]
Therefore,
\[\C_{X_i}=\left\langle\gcd\left(f_i(x),\ell_{i+1,i}(x),\ell_{i+2,i}(x),\ldots,\ell_{s,i}(x)\right)\right\rangle.
\]
Since $\C_{X_i}$ is a cyclic code over $\mathbb{Z}_{p^i}$, we may write $$\C_{X_i}=\langle h_i(x)\rangle=\left\langle h_{i,0}(x)+ph_{i,1}(x)+\cdots+p^{i-1}h_{i,i-1}(x)\right\rangle,$$ where $h_{i,i-1}(x)\mid h_{i,i-2}(x)\mid\cdots\mid h_{i,0}(x)\mid x^{\alpha_i}-1$. Then by %{\color{red}\cite[Theorem~4.2]{KL97} and \cite[Theorems~3.8 and~3.10]{DL04}}
Proposition~\ref{prop:GenDual}, the dual code of $\C_{X_i}$ is given by
\[(\C_{X_i})^\perp=\left\langle\sum_{k=0}^{i-1}p^k\left(\frac{x^{\alpha_i}-1}{h_{i,i-1-k}(x)}\right)^*\right\rangle.\]
% {\color{red}In particular, since $\C_{X_s}=\langle f_s(x)\rangle$, where $f_s(x)=f_{s,0}(x)+pf_{s,1}(x)+\cdots+p^{s-1}f_{s,s-1}(x)$, we have
% \[(\C_{X_s})^\perp=\left\langle\sum_{j=0}^{s-1}p^j\left(\frac{x^{\alpha_s}-1}{f_{s,s-1-j}(x)}\right)^*\right\rangle.\]
% }
This completes the proof.
\end{proof}

\section{Minimal generating set of a $\zpzps$-additive cyclic code}
Let $\C$ be a $\zpzps$-additive cyclic code. We have seen in the previous section that $\C$ can be described in terms of generator polynomials $\vg_1(x),\vg_2(x),\ldots,\vg_{s}(x)$. In this section, we give a minimal generating set of a $\zpzps$-additive cyclic code. In previous works, the generating sets for $\Z_2\Z_4$-additive, $\Z_2\Z_4\Z_8$-additive and $\Z_p\Z_{p^2}$-additive cyclic codes are given in \cite{ASA14}, \cite{Z248-cyclic}, and \cite{WS23}, respectively.\par 
Now, we generalize these results to $\zpzps$-additive cyclic codes. Let $\C=\langle\vg_1(x),\vg_2(x),\ldots,\vg_s(x)\rangle$ be a $\zpzps$-additive cyclic code, where $\vg_i(x)=(\ell_{i,1}(x)\mid\cdots\mid \ell_{i,i-1}(x)\mid f_i(x)\mid 0\mid\cdots\mid 0) \in\R_{\boldsymbol{\alpha}}$ and $f_i(x)=f_{i,0}(x)+pf_{i,1}(x)+\cdots+p^{i-1}f_{i,i-1}(x)\in \frac{\mathbb{Z}_{p^i}[x]}{\langle x^{\alpha_i}-1\rangle}$ with $f_{i,i-1}(x)\mid f_{i,i-2}(x)\mid \dots \mid f_{i,0}(x) \mid x^{\alpha_i}-1$. Then, for $1\leq j<i\leq s$, we define the polynomials 
%\widehat{f}_{i,0}(x)=\frac{x^{\alpha_i}-1}{f_{i,0}(x)}$ and $\widehat{f}_{i,j}(x)=\frac{f_{i,j-1}(x)}{f_{i,j}(x)}$.
\begin{equation}\label{eq:widehatf}
\widehat{f}_{i,j}(x)=
\begin{cases}
\dfrac{x^{\alpha_i}-1}{f_{i,0}(x)}, & j=0,\\[8pt]
\dfrac{f_{i,j-1}(x)}{f_{i,j}(x)}, & j\geq 1,
\end{cases}
\end{equation}
and, for $1\leq j\leq i\leq s$, the product of these polynomials
\begin{equation}\label{eq:Hij}
  H_{i,j}(x)=\prod_{t=0}^{j-1}\hat f_{i,t}(x),
\end{equation}
with the empty product $H_{i,0}(x)=1$. Simplifying the product, we obtain 
\begin{equation}\label{eq:Hij-simp}
  H_{i,j}(x)=\frac{x^{\alpha_i}-1}{f_{i,j-1}(x)}.
\end{equation}
Recall that, by definition, if $f_i(x)=0$, we take $f_{i,j}(x)=x^{\alpha_i}-1$ for each $0\leq j<i\leq s$. Then the following result determines the minimal generating sets for $\C$ as a $\mathbb{Z}_{p^s}$-module.

\begin{theorem}\label{theorem:MinGenSet}
Let $\C=\langle\vg_1(x),\vg_2(x),\ldots,\vg_s(x)\rangle$ be a $\zpzps$-additive cyclic code as given in  Theorem~\ref{theorem:genPoly}, where $\vg_i(x)=(\ell_{i,1}(x)\mid\cdots\mid \ell_{i,i-1}(x)\mid f_i(x)\mid 0\mid\cdots\mid 0) \in\R_{\boldsymbol{\alpha}}$. If we define the sets
$$\A_{i,j}=\left\{x^k H_{i,j}(x)*\vg_i(x):0\leq k\leq\deg(\widehat{f}_{i,j}(x))-1\right\},$$ 
for $0\leq j<i\leq s$. Then, $\A=\bigcup_{i=1}^{s}\bigcup_{j=0}^{i-1}\A_{i,j}$ forms a minimal generating set for $\C$ as a $\Z_{p^s}$-module. Moreover,
$$
|\C|=p^{\displaystyle\sum_{i=1}^{s}\sum_{j=0}^{i-1}(i-j)\deg(\widehat{f}_{i,j}(x))}.
$$
\end{theorem}

\begin{proof}
We prove the result by induction on $s$. If $s=1$, then $\C=\langle f_1(x)\rangle$ is a cyclic code over $\Z_p$. Since $f_1(x)=f_{1,0}(x)$ and $H_{1,0}(x)=1$, we have that
\[\A_{1,0}=\left\{x^kf_1(x):0\leq k\leq\deg(\widehat{f}_{1,0}(x))-1\right\}\]
forms a basis for $\C$ over $\Z_p$. Moreover, $|\C|=p^{\deg(\widehat{f}_{1,0}(x))}$.\par
Assume that the result is true for any $\Z_p\Z_{p^2}\cdots\Z_{p^{s-1}}$-additive cyclic code. Let $\C$ be a $\zpzps$-additive cyclic code. Then, as in the proof of Theorem~\ref{theorem:genPoly}, $\Psi_s(\C)=\langle f_s(x)\rangle$ and $\C_0=\ker(\Psi_s)=\langle\vg_1(x),\vg_2(x),\ldots,\vg_{s-1}(x)\rangle$. Since $(\C_0)_{X_1\cup\cdots\cup X_{s-1}}$ is a $\Z_p\Z_{p^2}\cdots\Z_{p^{s-1}}$-additive cyclic code, by the induction hypothesis, we have that
\[\A_0=\bigcup_{i=1}^{s-1}\bigcup_{j=0}^{i-1}\A_{i,j}\]
forms a minimal generating set for $\C_0$ as a $\Z_{p^s}$-module. Moreover, 
\[|\C_0|=p^{\displaystyle\sum_{i=1}^{s-1}\sum_{j=0}^{i-1}(i-j)\deg(\widehat{f}_{i,j}(x))}.\]
Now, let $\vc(x)\in\C$. Then there exist polynomials $a_i(x)\in\Z_{p^s}[x]$, for $1\leq i\leq s$, such that $\vc(x)=\sum_{i=1}^{s}a_i(x)*\vg_i(x)$. Since $\sum_{i=1}^{s-1}a_i(x)*\vg_i(x)\in\C_0=\langle\A_0\rangle$, it is sufficient to show that $a_s(x)*\vg_s(x)\in\langle\A\rangle$.\par
Since $\widehat{f}_{s,0}(x)$ is monic, by polynomial division in $\Z_{p^s}[x]$, there exist polynomials $q_0(x),r_0(x)\in\Z_{p^s}[x]$ such that $a_s(x)=q_0(x)\widehat{f}_{s,0}(x)+r_0(x)$, where $\deg(r_0(x))<\deg(\widehat{f}_{s,0}(x))$. By Equation~\eqref{eq:Hij}, we have $a_s(x)=r_0(x)H_{s,0}(x)+q_0(x)H_{s,1}(x)$. Now, dividing $q_0(x)$ by $\widehat{f}_{s,1}(x)$, we obtain $q_0(x)=q_1(x)\widehat{f}_{s,1}(x)+r_1(x)$, where $\deg(r_1(x))<\deg(\widehat{f}_{s,1}(x))$. Thus,
\begin{align*}
a_s(x)
&=r_0(x)H_{s,0}(x)
+\left(q_1(x)\widehat{f}_{s,1}(x)+r_1(x)\right)H_{s,1}(x)\\
&=r_0(x)H_{s,0}(x)+r_1(x)H_{s,1}(x)+q_1(x)H_{s,2}(x),
\end{align*}
where the last equality follows from the fact that $H_{s,2}(x)=H_{s,1}(x)\widehat{f}_{s,1}(x)$.

We continue this process by successively dividing $q_{j-1}(x)$ by $\widehat{f}_{s,j}(x)$, for $1\leq j\leq s-1$, to obtain $q_{j-1}(x)=q_j(x)\widehat{f}_{s,j}(x)+r_j(x)$, where $\deg(r_j(x))<\deg(\widehat{f}_{s,j}(x))$. Since $H_{s,j+1}(x)=H_{s,j}(x)\widehat{f}_{s,j}(x)$, after the final step, we obtain
\begin{align*}
a_s(x)=&\,r_0(x)H_{s,0}(x)+r_1(x)H_{s,1}(x)+\cdots+r_{s-1}(x)H_{s,s-1}(x)+q_{s-1}(x)H_{s,s}(x)\\
=&\sum_{j=0}^{s-1}r_j(x)H_{s,j}(x)+q(x)H_{s,s}(x),
\end{align*}
where $q(x)=q_{s-1}(x)$ and $\deg(r_j(x))<\deg(\widehat{f}_{s,j}(x))$, for $0\leq j\leq s-1$. Therefore,
\[
a_s(x)*\vg_s(x)=\sum_{j=0}^{s-1}r_j(x)H_{s,j}(x)*\vg_s(x)+q(x)H_{s,s}(x)*\vg_s(x).
\]

Then, for $0\leq j\leq s-1$, by the definition of $\A_{s,j}$ and the fact that $\deg(r_j(x))<\deg(\widehat{f}_{s,j}(x))$, we have $r_j(x)H_{s,j}(x)*\vg_s(x)\in\langle\A_{s,j}\rangle.$
\par

On the other hand, by Equation~\eqref{eq:Hij}, we have $H_{s,s}(x)=\frac{x^{\alpha_s}-1}{f_{s,s-1}(x)}$. Since $f_{s,s-1}(x)\mid f_{s,j}(x)$, for each $0\leq j\leq s-1$, we have that$H_{s,s}(x)f_s(x)\equiv0\pmod{x^{\alpha_s}-1}$. Consequently, $\Psi_s(H_{s,s}(x)*\vg_s(x))=0$. Since $\C_0=\ker(\Psi_s)$ is a $\Z_{p^s}[x]$-submodule of $\C$, it follows that
\[
q(x)H_{s,s}(x)*\vg_s(x)\in\C_0=\langle\A_0\rangle.
\]

Hence, $a_s(x)*\vg_s(x)\in\left\langle\A_0\cup\left(\bigcup_{j=0}^{s-1}\A_{s,j}\right)\right\rangle =\left\langle \bigcup_{i=1}^{s}\bigcup_{j=0}^{i-1}\A_{i,j}\right\rangle =\langle\A\rangle$.  Therefore, $\vc(x)\in\langle\A\rangle$.
\par
Conversely, since every element of $\A$ belongs to $\C$, we have that $\langle\A\rangle\subseteq\C$. Thus, $\A$ forms a minimal generating set for $\C$ as a $\Z_{p^s}$-module.\par
Finally, by the first isomorphism theorem, we have $|\C|=|\ker(\Psi_s)||\Psi_s(\C)|=|\C_0||\langle f_s(x)\rangle|$. We now determine the cardinality of $\langle f_s(x)\rangle$. By Equation~\eqref{eq:Hij}, we have
\[
x^{\alpha_s}-1=H_{s,s}(x)f_{s,s-1}(x)=\widehat{f}_{s,0}(x)\widehat{f}_{s,1}(x)\cdots\widehat{f}_{s,s-1}(x)f_{s,s-1}(x).
\]
Since $\gcd(\alpha_s,p)=1$, the reduction of $x^{\alpha_s}-1$ modulo $p$ is square-free. Thus, by the Chinese remainder theorem, we have
$$
\frac{\Z_{p^s}[x]}{\langle x^{\alpha_s}-1\rangle}\cong\left(\prod_{j=0}^{s-1}\frac{\Z_{p^s}[x]}{\langle\widehat{f}_{s,j}(x)\rangle}\right)\times\frac{\Z_{p^s}[x]}{\langle f_{s,s-1}(x)\rangle}.
$$
Recall that $f_s(x)=f_{s,0}(x)+pf_{s,1}(x)+\cdots+p^{s-1}f_{s,s-1}(x)$. Since $\widehat{f}_{s,j}(x)\mid f_{s,t}(x)$ for $0\leq t<j$, we have that
\[
f_s(x)\equiv p^j\left(f_{s,j}(x)+pf_{s,j+1}(x)+\cdots+p^{s-j-1}f_{s,s-1}(x)\right)\pmod{\widehat{f}_{s,j}(x)}.\]
Moreover, since $\widehat{f}_{s,j}(x)$ and $f_{s,j}(x)$ are coprime, whenever $\widehat{f}_{s,j}(x)$ is nonconstant, the polynomial $f_{s,j}(x)+pf_{s,j+1}(x)+\cdots+p^{s-j-1}f_{s,s-1}(x)$ is a unit in $\Z_{p^s}[x]/\langle\widehat{f}_{s,j}(x)\rangle$. Hence, in the corresponding quotient ring, we have $\langle f_s(x)\rangle=\langle p^j\rangle$. Also, since $f_{s,s-1}(x)\mid f_{s,t}(x)$ for $0\leq t\leq s-1$, we have $f_s(x)\equiv 0\pmod{f_{s,s-1}(x)}$. Consequently, $\langle f_s(x)\rangle\cong\prod_{j=0}^{s-1}p^j\left(\frac{\Z_{p^s}[x]}{\langle\widehat{f}_{s,j}(x)\rangle}\right)$. Therefore, 
$$|\langle f_s(x)\rangle|=\prod_{j=0}^{s-1}p^{(s-j)\deg(\widehat{f}_{s,j}(x))}=p^{\displaystyle\sum_{j=0}^{s-1}(s-j)\deg(\widehat{f}_{s,j}(x))}.$$
Hence, by the induction hypothesis, we have
\begin{align*}
|\C|=|\C_0|\,|\langle f_s(x)\rangle|&=p^{\displaystyle\sum_{i=1}^{s-1}\sum_{j=0}^{i-1}(i-j)\deg(\widehat{f}_{i,j}(x))}p^{\displaystyle\sum_{j=0}^{s-1}(s-j)\deg(\widehat{f}_{s,j}(x))}\\
&=p^{\displaystyle\sum_{i=1}^{s}\sum_{j=0}^{i-1}(i-j)\deg(\widehat{f}_{i,j}(x))}.
\end{align*}
This completes the proof.
\end{proof}

\begin{example}\label{ex:genSetsZ3Z9}\em
Let $\C'=\langle \vg_1(x),\vg_2(x)\rangle$ be a $\Z_3\Z_9$-additive cyclic code of type $(4,2;2,1)$ defined in Example~\ref{ex:GenPolyZ3Z9}, with $\vg_1(x)=(x^2+2\mid 0)$ and $\vg_2(x)=(x+2\mid 4x+5)$, where 
\begin{align*}
f_1(x)&=f_{1,0}(x)=x^2+2\in\mathbb{Z}_3[x]/\langle x^4-1\rangle\\
f_2(x)&=f_{2,0}(x)+3f_{2,1}(x)=(x-1)+3(x-1)\in\mathbb{Z}_9[x]/\langle x^2-1\rangle.
\end{align*}
Then, we have
\begin{align*}
\hat f_{1,0}(x)&=\frac{x^4-1}{x^2+2}=x^2+1,\\
\hat f_{2,0}(x)&=\frac{x^2-1}{f_{2,0}(x)}=x+1,\\
\hat f_{2,1}(x)&=\frac{f_{2,0}(x)}{f_{2,1}(x)}=\frac{x-1}{x-1}=1.
\end{align*}
So, $\deg\hat f_{1,0}(x)=2,\deg\hat f_{2,0}(x)=1$ and $\deg\hat f_{2,1}(x)=0$. Since $\deg\hat f_{2,1}(x)=0$, we have $\A_{2,1}=\emptyset$. Moreover, since $H_{i,0}(x)=1$ for $i\geq 1$,
\begin{align*}
\A_{1,0}&=\big\{x^k*\vg_1(x):0\le k\le1\big\}=\big\{(x^2+2\mid0),\ (x^3+2x\mid0)\big\},\\
\A_{2,0}&=\big\{x^k*\vg_2(x):0\le k\le0\big\}=\big\{(x+2\mid4x+5)\big\}.
\end{align*}
Hence, 
\[
  \A=\A_{1,0}\cup \A_{2,0}=\big\{(x^2+2\mid0),\,(x^3+2x\mid0),\,(x+2\mid4x+5)\big\}
\]
is a minimal generating set of $\C'$ as a $\mathbb{Z}_9$-module with $|\A_{1,0}|=2$ and $|\A_{2,0}|=1$. By Theorem~\ref{theorem:MinGenSet}, \[
  |\C'|=p^{\sum_i\sum_j(i-j)\deg(\hat f_{i,j}(x))}
      =3^{(1-0)\cdot2+(2-0)\cdot1}=3^{4}=81,
\]
which matches the size $|\C'|=3^{t_1+2t_2}=3^{2+2}=81$ computed from the stated type $(4,2;2,1)$.
\end{example}

\begin{example}\label{ex:genSetsZ3Z9Z27}\em
Recall from Example 4.7 that $\C=\langle \vg_1(x),\vg_2(x),\vg_3(x)\rangle$ is a $\mathbb{Z}_3\mathbb{Z}_9\mathbb{Z}_{27}$-additive cyclic code of length $(\alpha_1,\alpha_2,\alpha_3)=(4,2,5)$ with $\vg_1(x)=(x^2+2\mid0\mid0)$, $\vg_2(x)=(x+2\mid4x+5\mid0)$ and $\vg_3(x)=(1\mid1\mid x+11)$, where $f_1(x)$, $f_2(x)$ are exactly as in Example~\ref{ex:genSetsZ3Z9} and, over $\mathbb{Z}_{27}$,
\[
f_3(x)=f_{3,0}(x)+3f_{3,1}(x)+9f_{3,2}(x)= (x-1)+3+9. 
\]
The values $\hat f_{1,0}(x)=x^2+1$, $\hat f_{2,0}(x)=x+1$, $\hat f_{2,1}(x)=1$ are as in Example~\ref{ex:genSetsZ3Z9}. For $i=3$
\begin{align*}
  \hat f_{3,0}(x)&=\frac{x^5-1}{f_{3,0}(x)}=x^4+x^3+x^2+x+1,\\
  \hat f_{3,1}(x)&=\frac{f_{3,0}(x)}{f_{3,1}(x)}=x-1,\\
  \hat f_{3,2}(x)&=\frac{f_{3,1}(x)}{f_{3,2}(x)}=1.
\end{align*}
So, $\deg\hat f_{3,0}(x)=4$, $\deg\hat f_{3,1}(x)=1$, $\deg\hat f_{3,2}(x)=0$. The sets $\A_{2,1}$ and $\A_{3,2}$ are empty, since $\deg\hat f_{2,1}(x)=\deg\hat f_{3,2}(x)=0$. The remaining sets are $\A_{1,0}=\big\{(x^2+2\mid0\mid0),\ (x^3+2x\mid0\mid0)\big\}$, $\A_{2,0}=\big\{(x+2\mid4x+5\mid0)\big\}$ and
\begin{align*}
  \A_{3,0}&=\big\{x^k*\vg_3(x):0\le k\le3\big\}\\
  &=\Big\{(1\mid1\mid x+11),\ (x\mid x\mid x^2+11x),\ (x^2\mid1\mid x^3+11x^2),\
  (x^3\mid x\mid x^4+11x^3)\Big\},
\end{align*}
since $H_{i,0}(x)=1$, for $i\geq 1$. Also, $H_{3,1}(x)=\hat f_{3,0}(x)=x^4+x^3+x^2+x+1$,
\[
  \A_{3,1}=\big\{H_{3,1}(x)*\vg_3(x)\big\}
  =\Big\{\big(x^3+x^2+x+2\ \mid\ 2x+3\ \mid\ 12x^4+12x^3+12x^2+12x+12\big)\Big\},
\]
where the three components were reduced modulo $x^4-1$ over $\mathbb{Z}_3$, modulo $x^2-1$ over $\mathbb{Z}_9$ and modulo $x^5-1$ over $\mathbb{Z}_{27}$, respectively. Thus
\[
  \A=\A_{1,0}\cup \A_{2,0}\cup \A_{3,0}\cup \A_{3,1}
\]
is a minimal generating set of $\C$ as a $\mathbb{Z}_{27}$-module, with
$|\A_{1,0}|=2,\ |\A_{2,0}|=1,\ |\A_{3,0}|=4,\ |\A_{3,1}|=1$, i.e.\ $|\A|=8$. By Theorem~\ref{theorem:MinGenSet},
\[
  |\C|=3^{(1-0)\cdot2+(2-0)\cdot1+(2-1)\cdot0+(3-0)\cdot4+(3-1)\cdot1+(3-2)\cdot0}=3^{18},
\]
matching $|\C|=3^{t_1+2t_2+3t_3}=3^{2+4+12}=3^{18}$ for the stated type $(4,2,5;2,2,4)$.
\end{example}

\end{document}